\documentclass[a4paper,11pt]{article}
\usepackage{jcappub} 
\usepackage{amsmath,amssymb,mathtools,bm}
\usepackage{amsthm}
\usepackage{graphicx, color, hepunits}
\usepackage[dvipsnames]{xcolor}
\usepackage{float}
\usepackage{filecontents}
\usepackage{multirow}
\usepackage[english]{babel}
\usepackage{braket}

\usepackage{hyperref}
\hypersetup{
     colorlinks   = true,
     citecolor    = red,
	 linkcolor=blue
}
\usepackage{soul}

\usepackage{overpic}
\usepackage{epsfig}
\usepackage{graphicx}  
\usepackage{url}
\usepackage{color}
\usepackage{tikz}

\usetikzlibrary{arrows.meta,decorations.markings,calc,decorations.pathreplacing}
\definecolor{tstarcolor}{RGB}{178,34,34}

\usepackage{float}
\usepackage[export]{adjustbox}
\usepackage{cleveref}
\usepackage{booktabs}

\usepackage[lofdepth,lotdepth,caption=false,justification=RaggedRight]{subfig}

\newcommand{\es}[2] {\begin{equation} \label{#1} \begin{split} #2 \end{split} \end{equation}}

\newcommand{\D}{{\rm d}}

\input{macro}

\begin{document}

\title{\LARGE{Scalar-Induced Gravitational Waves Across a Kination-Radiation Transition}}

\author[a]{Subham Chakraborty}
\affiliation[a]{Institute of Cosmology, Department of Physics and Astronomy, Tufts University, Medford, MA 02155, USA}

\author[a]{Soubhik Kumar}

\author[b,c,e]{Hanwen Tai}
\affiliation[b]{Department of Physics, University of Chicago, Chicago, IL 60637, USA}

\author[b,c,d,e]{Lian-Tao Wang}

\affiliation[c]{Enrico Fermi Institute, University of Chicago, Chicago, IL 60637, USA}
\affiliation[d]{Kavli Institute for Cosmological Physics, University of Chicago, Chicago, IL 60637, USA}
\affiliation[e]{Leinweber Institute for Theoretical Physics, University of Chicago, Chicago, IL 60637, USA}

\abstract{Scalar-induced gravitational waves (SIGW) are a promising probe of the early Universe, carrying information about primordial scalar perturbations on sub-parsec length scales and the equation of state (EOS) of the pre-Big Bang Nucleosynthesis era. 
For a constant, post-inflationary EOS the SIGW spectrum can be obtained analytically, but a non-trivially evolving EOS requires a full numerical solution of the relevant Boltzmann equations.
We address this for the first time for a transition from kination to radiation domination era, resolving the transition dynamically rather than matching constant EOS solutions.
We consider two concrete realizations: (i) kination driven by axion rotation, and (ii) a scalar field on an exponential potential approaching a scaling attractor.
In both cases, we compute the SIGW spectrum in the Newtonian gauge and verify its qualitative form by analytical estimates.
While we present SIGW spectra for a scale-invariant primordial scalar power spectrum, our methods can be straightforwardly adapted to an arbitrary scalar power spectrum.}	

\maketitle

\section{Introduction}
Cosmic inflation is the leading paradigm to explain the observed fluctuations in the cosmic microwave background (CMB) and the large-scale structure (LSS) of the Universe.
However, CMB and LSS probe a relatively small range of cosmological modes, corresponding to $\sim$10 $e$-folds of inflation.
In practice, however, (observable) inflation could have continued for much longer, perhaps over 50-60 $e$-folds, and produced significantly smaller scale modes than those probed in CMB and LSS. 
While CMB and LSS stringently constrain the properties (e.g., the power spectrum) of modes with comoving wavenumbers $k \sim 10^{-4}-1$/Mpc~\cite{Planck:2018jri, Chabanier:2019eai}, modes with much smaller wavelengths are less well constrained. Nonetheless, precisely those small-scale modes record how inflation progressed after the CMB and LSS-observable modes were generated.
As a result, understanding the properties of small-scale modes is important to uncover the physics of inflation, and potentially how inflation ended via reheating.

A variety of probes have been developed to understand the primordial perturbations with $k\gtrsim 1$/Mpc.
These include CMB spectral distortions (e.g.,~\cite{Chluba:2012we, Cyr:2026pic}), astrometry (e.g.,~\cite{VanTilburg:2018ykj}), microlensing (e.g.,~\cite{Delos:2023fpm}), ultra-compact  minihalo (UCMH) formation (e.g,~\cite{Bringmann:2011ut, Bringmann:2025cht}), and not-quite primordial black hole (NQPBH) formation~\cite{Qin:2025ymc, Kumar:2026vev}.
However, for $k\gtrsim 10^6$/Mpc these probes rapidly lose their sensitivity.
Gravitational wave (GW) observatories provide a powerful, complementary opportunity to probe such $k$ modes.
This relies on a robust effect of General Relativity: in second-order cosmological perturbation theory, scalar density perturbations source tensor perturbations, leading to `scalar-induced gravitational waves' (SIGW)~\cite{Ananda:2006af, Baumann:2007zm}; see~\cite{Domenech:2021ztg} for a review.
Crudely, the scalar density perturbations with sizes $\sim k$ source GW with frequency $f \sim k/(2\pi)$, which can be rewritten as $f \sim {\rm nHz}~ (k/(10^6~{\rm Mpc}^{-1}))$.
Thus GW observations via pulsar timing arrays (sensitive to $\sim$nHz)~\cite{NANOGrav:2023gor}, space-based ($\sim$mHz)~\cite{LISA:2024hlh}, and ground-based ($\sim$10-100~Hz)~\cite{KAGRA:2021kbb, Evans:2021gyd, ET:2025xjr} interferometers can probe modes as small as $k\sim 10^{6}$/Mpc, $10^{12}$/Mpc, $10^{16-17}$/Mpc, respectively.

SIGW get sourced primarily when the modes re-enter the horizon, and its spectrum depends sensitively on the equation of state (EOS) of the Universe at that and subsequent times.
Since modes with $k\gtrsim 10^{6}$/Mpc re-enter the horizon prior to Big-Bang Nucleosynthesis (BBN) and the EOS of the pre-BBN Universe is unknown, the SIGW spectrum, even for a fixed primordial power spectrum, is uncertain.
Turning this around, SIGW searches are therefore sensitive not only to the properties of small-scale inflationary perturbations, but also to the unknown pre-BBN epoch.
To utilize this, however, we need to understand the SIGW spectrum for a wide variety of pre-BBN EOS.
For a constant EOS $w$, including standard radiation domination, the SIGW spectrum has been computed semi-analytically~\cite{Kohri:2018awv, Espinosa:2018eve, Domenech:2019quo, Domenech:2020kqm}.
On the other hand, when the EOS changes non-trivially with time, in general, SIGW spectrum needs to be computed numerically.

Within the Standard Model (SM) itself, the EOS changes non-trivially during the QCD epoch.
In addition, many beyond SM scenarios indeed predict non-trivial EOS before BBN, including a transient epoch of early matter domination, kination, and cosmological stasis~\cite{Dienes:2021woi}; see~\cite{Allahverdi:2020bys} for a review.
Several previous work has focused on these scenarios, including transition involving an early matter dominated era~\cite{Assadullahi:2009nf, Alabidi:2013lya, Inomata:2019zqy, Inomata:2019ivs, Pearce:2023kxp, Kumar:2024hsi}, changing EOS due to various transitions in the Standard Model~\cite{Hajkarim:2019nbx, Abe:2020sqb, Du:2026oim}, scenarios involving primordial black hole domination~\cite{Inomata:2020lmk}, and cosmological stasis~\cite{Dienes:2026vum}.
Ref.~\cite{Harigaya:2023pmw} computed the SIGW sourced during a pure kination era using an analytical approach and remaining agnostic about how kination ends.
However, to the best of our knowledge, a dedicated study that dynamically describes a kination-to-radiation (KR) transition and solves the Boltzmann equations to obtain SIGW strength, has not been performed.
We do this in the present work. 

We consider two explicit microphysical scenarios which exhibit KR transitions.
First, we study a rotating axion field whose rotational kinetic energy initially dominates the energy density of the Universe, leading to kination \cite{Co:2019wyp, Co:2021lkc, Gouttenoire:2021wzu, Gouttenoire:2021jhk}.
However, this energy density dilutes faster than an existing radiation bath, and thus the kination epoch ends via radiation domination.
We describe this transition by solving the associated homogeneous quantities.
We then consider the perturbations of the (angular) axion field, the radial mode, and the radiation bath, to track the evolution of the gravitational potential.
Similar to~\cite{Kumar:2024hsi}, we find a relative velocity perturbation between the axion and the radiation component contributes non-trivially.
By solving the associated Boltzmann equations, we derive the SIGW spectrum that captures the KR transition dynamically.

In our second example, we consider a scalar field $\varphi$ rolling on an exponential potential $\propto \exp(-\lambda\varphi)$.
We assume initially $\varphi$ dominates the energy density of the Universe.
For $\lambda^2>4$, the energy density in $\varphi$ dilutes faster than radiation, which gives rise to the stiff era.
Similar to the axion rotation scenario, an existing radiation bath energy density becomes relatively significant after some time evolution.
However, unlike the axion scenario, the $\varphi$ field does not dilute away completely, and rather it `tracks' the radiation energy density~\cite{Ferreira:1997hj, Copeland:1997et}.
As a result, there is again a KR transition, except in the final radiation era, both the scalar field energy density and radiation energy density are significant.
We describe this homogeneous cosmology in detail and then parametrize the cosmological perturbations in the relevant species.
By solving the Boltzmann equations, we derive the SIGW spectrum as before.
Notably, the SIGW spectrum shows oscillations due to the non-trivial dynamics of the scalar field on the exponential potential, while such oscillations are absent in the axion rotation scenario.

A related study, Ref.~\cite{Bodas:2025wef}, considers SIGW in a more complete axion rotation cosmology, including the onset of kination and possible axion isocurvature fluctuations. The two analyses overlap most directly for modes that reenter the horizon during kination, for which both find the characteristic rising behavior ($\Omega_{\rm GW}(k) \propto k$). Our work instead focuses on resolving the KR transition dynamically, providing a continuous treatment of the spectrum around the transition scale, while Ref.~\cite{Bodas:2025wef} also addresses modes entering before the onset of kination and GW production sourced by axion isocurvature.

The rest of the work is organized as follows.
In Section~\ref{sec:homogeneous_cosmo} we describe the homogeneous cosmology for both the scenarios.
We consider cosmological perturbations and derive the Boltzmann equations in Section~\ref{sec:pert}.
We solve these and obtain the resulting SIGW spectrum for the both the scenarios in Section~\ref{sec:gw}.
We conclude in Section~\ref{sec:conc}.

\paragraph{Notation.} Spacetime dependent quantities are decomposed into the form $Q = \bar{Q}+\delta^{(1)} Q+ \frac{1}{2}\delta^{(2)}Q$, where $\bar{Q}$ is the homogeneous background that depends only on time, and $\delta^{\bullet} Q$ are the first/second-order perturbations that depend on the full set of spacetime coordinates. The equation of motion (EOM) of $Q$ is denoted as $\cE_{Q}=0$.
We denote the conformal Hubble parameter by $\ch = a'/a$, and $Q^\pr \equiv  \p_\eta Q$ denotes a time derivative with respect to the conformal time $\eta$, while  $\dot{Q} \equiv  \p_t Q $ denotes a time derivative with respect to the cosmic time $t$.

\section{Homogeneous Kination Cosmology}\label{sec:homogeneous_cosmo}
In this section, we describe two scenarios in which kination occurs for a period of time and ends with radiation domination.
\subsection{Axion Rotation}
We first discuss the example of a rotating complex scalar field.
We take complex scalar action to be,
\es{eq:gen_field_action}{
S = \int \D^4 x \sqrt{-g}\left(-M(|\phi|)|\partial_\mu \phi|^2 - U(|\phi|)\right),
}
where the kinetic term is non-canonical and contains a function $M(|\phi|)$ that we specify later. 
We decompose $\phi$ in terms of a radial and an angular mode: $\phi \equiv  r \exp(\iu \theta)/\sqrt{2}$.
In this section, we focus on the homogeneous equations and denote the associated quantities with an overbar.
The equations satisfied by these are given by,
\es{eq:eom_r_bar}{
\cE_{\bar{r}}\equiv \bar{r}^{\pr\pr} + 2 \ch \bar{r}^\pr + a^2 \left.\frac{\p_r U }{M}\right|_{\bar{r} } + \frac{1}{2}\left(\bar{r}^{\pr 2} -\bar{r}^{ 2} \bar{\theta}^{\pr 2}  \right) \left.\frac{\p_r M }{M}\right|_{\bar{r} }  - \bar{r} \bar{\theta}^{\pr 2}=0,
}
and 
\es{eq:eom_theta_bar}{
\cE_{\bar{\theta}^\pr}\equiv \bar{\theta}^{\pr\pr} + 2\ch \bar{\theta}^\pr + \left(\frac{2}{\bar{r}} + \left.\frac{\p_r M }{M}\right|_{\bar{r} } \right) \bar{r}^\pr \bar{\theta}^\pr =0,
}
where the radial gradient of the logarithm of the field space moment of inertia, $J(r)\equiv  M(r)r^2$, is given by
\es{eq:def_X}{X(r)\equiv {\D \over \D r}\ln J(r)= \frac{2}{{r}}+ \frac{\p_r M }{M}.}
A vanishing $X(r)$ implies angular motion exerts no radial force.

The ambient radiation component satisfies,
\es{eq:eom_rho_ra}{
\bar\rho_{\ra}^\prime + 4 \ch  \bar\rho_{\ra}=0.
}
Together, the scalar field and the radiation component determine the Hubble expansion as,
\es{eq:Friedmann_1}{
3 a^{-2} \mpl^2 \ch^2 = \bar{\rho}_{\ra} +  \frac{1}{2} a^{-2} M(\bar{r}) \left( \bar{r}^{\prime 2} + \bar{r}^{ 2} \bar{\theta}^{\prime 2}  \right) + U(\bar{r}),
}
where the reduced Planck scale $\mpl\equiv (8\pi G_{\mathrm{N}})^{-1/2}$ is given in terms of the Newton's constant $G_{\mathrm{N}}$.
The system of equations~\eqref{eq:eom_r_bar},~\eqref{eq:eom_theta_bar},~\eqref{eq:eom_rho_ra}, and~\eqref{eq:Friedmann_1} are closed, and we solve for four zeroth-order functions $\Set{a, \bar{\rho}_\ra, \bar{r}, \bar{\theta}^\pr } $ given appropriate initial conditions.

We can already infer the solution to~\eqref{eq:eom_rho_ra} which is simply given by, 
\es{eq:rho_ra_explicit}{
 \bar\rho_{\ra}(\eta) =  \bar\rho_{\ra,\ini} \frac{a^4_{\ini}}{a(\eta)^4},
}
in terms of an initial scale factor $a_\ini$ and an initial radiation energy density $ \bar\rho_{\ra,\ini}$.
The solution to~\eqref{eq:eom_theta_bar} just gives an integral-of-motion, namely, the angular momentum of the field or a comoving PQ charge
\es{}{
\cQ_{\rm PQ} \equiv  a^2 M(\bar{r}) \bar{r}^2\bar{\theta}^{\pr} = a^2 J(\bar{r}) \bar{\theta}^{\pr},
}
which is conserved.
In terms of this, the radial mode dynamics is given by
\es{eq:eom_r_bar_l}{
0=\cE_{\bar r } = \bar{r}^{\pr\pr} + 2 \ch \bar{r}^\pr + a^2 \left.\frac{\p_r U }{M}\right|_{\bar{r} } + \frac{1}{2}\left(\bar{r}^{\pr 2} -\bar{r}^{ 2} \bar{\theta}^{\pr 2}  \right) \left.\frac{\p_r M }{M}\right|_{\bar{r} }  - {\cQ_{\rm PQ}^2 \over a^4 M(\bar{r})^2 \bar{r}^3},
}
and the Friedmann equation reduces to,
\es{eq:Friedmann_1_l}{
3 a^{-2} \mpl^2 \ch^2 = \bar{\rho}_{\ra} +  \frac{1}{2} a^{-2} M(\bar{r}) \left( \bar{r}^{\prime 2} +  {\cQ_{\rm PQ}^2 \over a^4 M(\bar{r})^2 \bar{r}^2}  \right) + U(\bar{r}).
}
Thus, there is an effective potential for the radial mode when the angular momentum barrier is included:
\es{}{
V_{\rm eff}(\bar{r}) = {\cQ_{\rm PQ}^2 \over 2 a^6 J(\bar{r}) } + U(\bar{r}).
}
In terms of this effective potential,~\eqref{eq:eom_r_bar_l} can be written as,
\es{eq:eom_r_bar_fin}{
\bar{r}^{\pr\pr} + 2 \ch \bar{r}^\pr + a^2 \left.\frac{\p_r V_{\rm eff} }{M}\right|_{\bar{r} } + \frac{1}{2}\bar{r}^{\pr 2} \left.\frac{\p_r M }{M}\right|_{\bar{r} }=0.
}

Since our goal in this work is to model a KR transition, we first ask under what conditions kination can occur.
We note from $V_{\rm eff}$ that if the radial mode is static and settled at the minimum of $U$, which we take be zero, then $V_{\rm eff}$ dilutes as $1/a^6$, 
characteristic of a kination epoch.
Demanding $\bar{r}$ is static implies, via~\eqref{eq:eom_r_bar_fin}, $\bar{r}''=\bar{r}'=0$, along with $\partial_r V_{\rm eff}=0$. 
Given the time dependence of $V_{\rm eff}$ via the $a^6$ factor, this condition is not satisfied in general.
However, for special choices of $U$ and $J$ such that
\es{eq:static_r}{
\left.\partial_r U(r)\right|_{\bar{r} } = 0, \qquad \left.\partial_r  J(r) \right|_{\bar{r}} = 0,
}
we can obtain a non-zero static solution for $\bar{r}$.
This immediately shows that for a canonical kinetic term $M(r)=1$, we cannot have such a solution.
As an example, we consider the Lagrangian from Ref.~\cite{Co:2024oek}, which gives\footnote{The subscript $(-)_P$ in \cite{Co:2024oek} denotes the complex field, which is $\phi$ here. }
\es{eq:def_M_U}{
M(r) = 1+\frac{4v_{\mathrm{PQ}}^4}{r^4},\quad U(r) = \frac{1}{2} m_{\phi}^2 r^2 \left(1+\frac{ 4r_{\phi}^2 v_{\mathrm{PQ}}^4}{r^4}\right) - \Lambda.}
For this choice, both the conditions in~\eqref{eq:static_r} are satisfied at $r=\sqrt{2}v_{\rm PQ}$, for $r_{\phi}=1$.

\begin{figure}[htbp]
    \centering
    \includegraphics[width=0.85\linewidth]{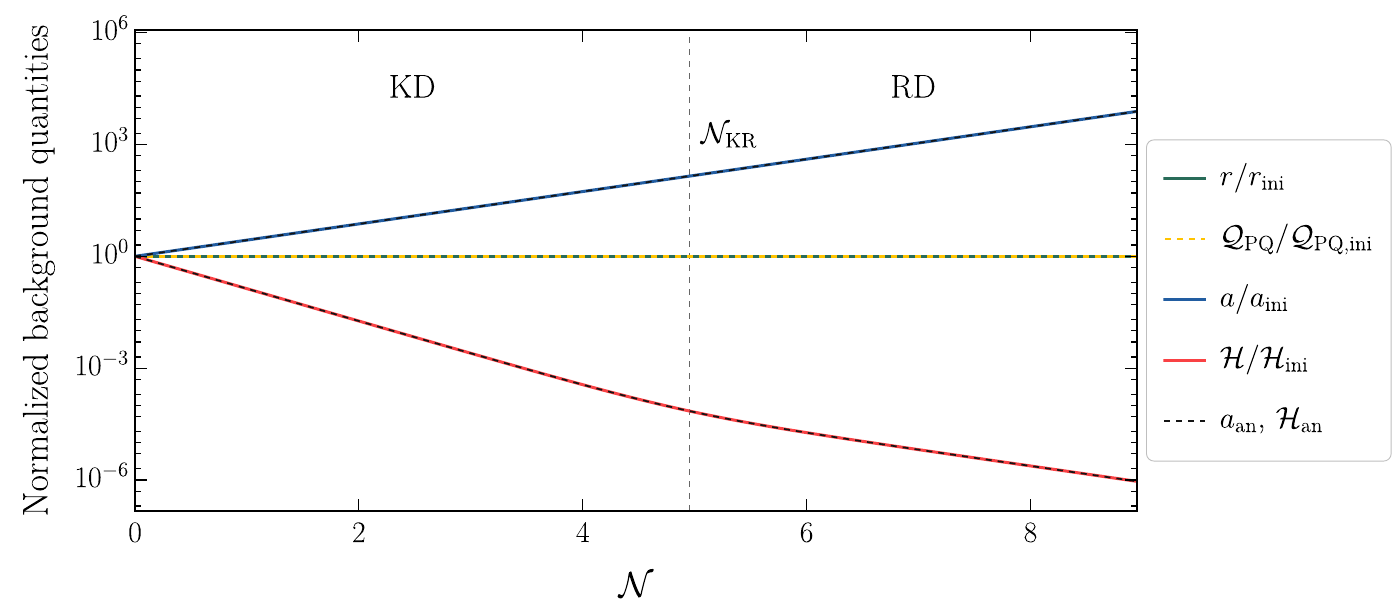}
    \caption{Various background quantities in the axion rotation scenario. The analytical approximations, $a_{\rm an}$ and ${\cal H}_{\rm an}$, derived in App.~\ref{sec:aH_anal}, are also illustrated and these closely match the full numerical solution. All the quantities are normalized with respect to their initial values. The symbol ${\cal N}_{\rm KR}$ denotes the transition between kination domination (KD) and radiation domination (RD) epochs when the two energy densities are equal.}
\label{fig:axion_bkg}
\end{figure}

\begin{figure}[htbp]
    \centering
    \includegraphics[width=0.75\linewidth]{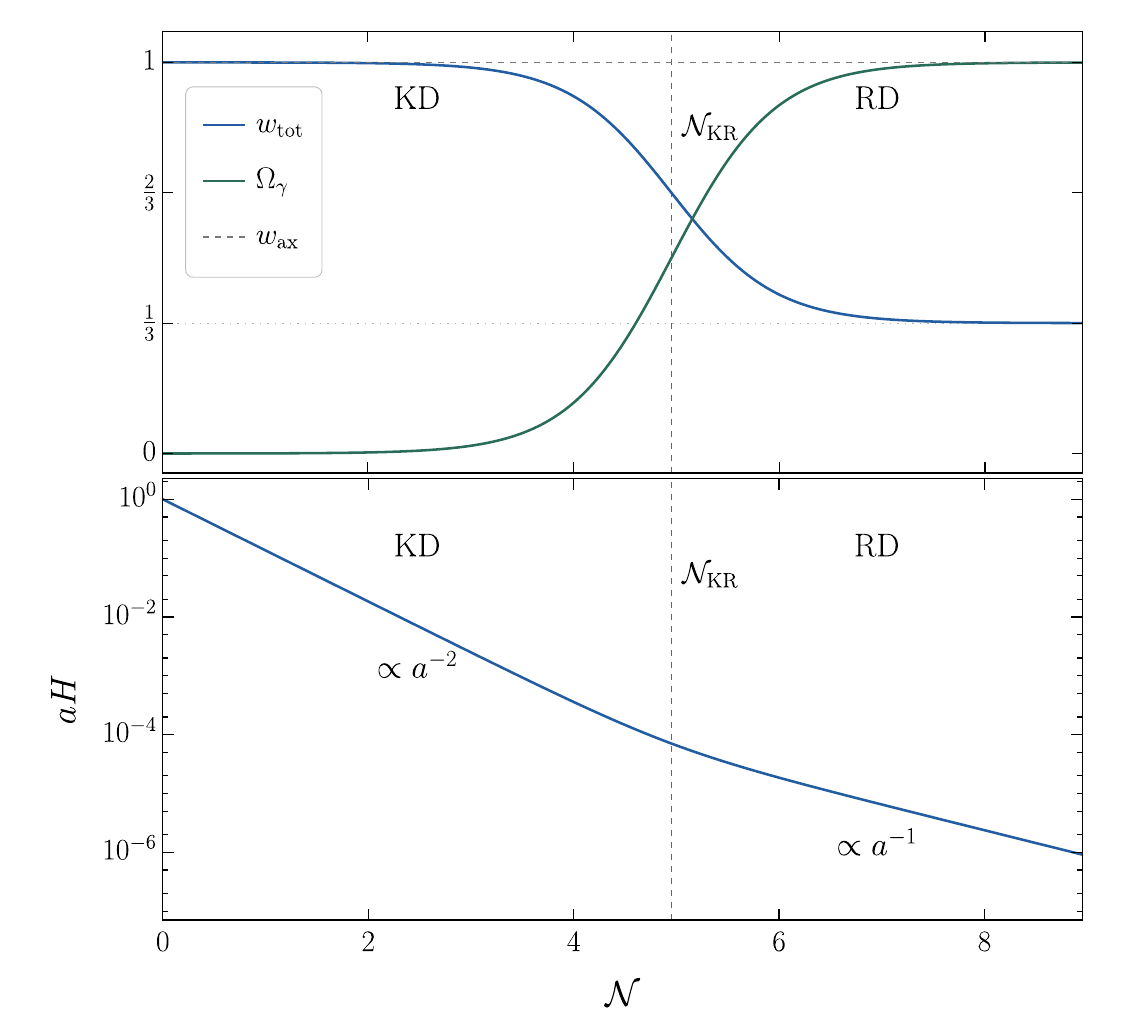}
    \caption{KD to RD transition. In the upper panel, the total EOS $w_{\rm tot}$, the fractional radiation abundance $\Omega_\gamma$, and the axion EOS $w_{\rm ax}$ are shown as a function of $e$-folding. In the lower panel, the behavior of the conformal Hubble scale is shown. 
    } 
    \label{fig:KD_RD_history}
\end{figure}

As a consistency check, we numerically solve Eqs.~\eqref{eq:eom_r_bar},~\eqref{eq:eom_theta_bar},~\eqref{eq:eom_rho_ra}, and~\eqref{eq:Friedmann_1} to determine $a(\eta),\bar{r}(\eta), \bar{\theta}(\eta)$, starting with an initial condition $\bar{r}(\eta_{\rm ini})= \sqrt{2} v_{\rm PQ}$.
In Figure~\ref{fig:axion_bkg}, we see that $\bar{r}$ and $\cQ_{\rm PQ}$ remain constant.
The EOS $w$ is defined via,
\es{eq:def_w}{
        w_{\rm tot} \equiv  \frac{\bar{p}_{\tot}}{\bar{\rho}_{\tot}} = \frac{ \frac{1}{3}\bar\rho_{\ra} + \cK_\f - U(\bar{r})}{\bar\rho_{\ra} +\cK_\f + U(\bar{r})}, \qquad  w_{\f} \equiv  \frac{\bar{p}_{\f}}{\bar{\rho}_{\f}} = \frac{ \cK_\f - U(\bar{r})}{\cK_\f + U(\bar{r})} \simeq 1,
} where $\cK_\f$ is the axion kinetic defined in~\eqref{eq:def_kinetics_field}.
We note that $w_{\rm tot} $ goes from $1$ to $1/3$, since the energy density in the kination sector dilutes faster than that in the radiation sector.
This is illustrated  in Figure~\ref{fig:KD_RD_history}, as a function of the number of $e$-folds after the initial time: $\cN \equiv \ln \left( a / a_{\ini} \right)$.

We obtain early-time background evolution by seeking solutions where the radial field admits a Taylor expansion about a finite, nonzero value $\bar r_0$. For nonzero conserved charge and finite $J(\bar r_0)$, the leading rotational energy scales as $\cK_\theta\propto a^{-6}$ and dominates radiation and a finite potential at sufficiently early times.
Here $\cK_\theta$ is the kinetic energy of the angular mode and is defined in~\eqref{eq:def_kinetics_field}.
The resulting kination scale factor dependence $a^2\propto\eta$, together with a finite $\cQ_{\rm PQ}=a^2J(\bar r)\bar\theta^\pr$, requires $\bar\theta^\pr\propto\eta^{-1}$ and hence a logarithmic term in $\bar\theta$. We therefore adopt the following ansatz
\begin{equation}\label{eq:reg_ansatz}
    \begin{aligned}
        \bar{r}(\eta) =  \sum_{n=0}^{\infty}  \bar{r}_n \eta^n\in \mathbb{R}[[\eta]],\qquad \bar{\theta}(\eta) = \bar{\theta}_{\ln} \ln\frac{\eta}{\eta_*} + \sum_{n=0}^\infty  \bar{\theta}_n \eta^n.
    \end{aligned}
\end{equation}
Substituting \eqref{eq:reg_ansatz} into the radial EOM \eqref{eq:eom_r_bar}, the coefficient of $\eta^{-2}$ gives
\begin{equation}
    0=-\frac{\bar r_0^2\bar\theta_{\ln}^2}{2}X(\bar r_0),\quad \cQ_{\rm PQ}\ne0 \implies  X(\bar r_0)=0.
\end{equation}
Thus the leading radius lies at $\bar{r}_0 = \sqrt{2} v_{\rm PQ} $, while higher-order matching determines any subsequent radial evolution. 

For the selected model, $r_\phi=1$ and the orbit satisfies $\p_rU(\bar r_0)=0$, admitting an exact constant-radius solution. This conclusion does not require $U(\bar r_0)=0$. However, choosing the cosmological constant so that $U(\bar r_0)=0$, the Friedmann equation reduces exactly to the kination+radiation system solved in App.~\ref{sec:aH_anal}. The corresponding early-time expansions determine the angular evolution and provide initial data at a finite $\eta_\ini\ll\eta_*$, where $\eta_*$ is close to the kination-radiation equality. 
The leading behavior then is,

\begin{equation}
    \bar r_\ini=\bar r_0,\qquad \bar r_\ini^\pr=0,\qquad \bar\theta_\ini^\pr=\frac{\cQ_{\rm PQ}}{a_\ini^2J(\bar r_0)}=\frac{\bar\theta_{\ln}}{\eta_\ini \left( 1+\eta_\ini/(2\eta_*)\right)}.
\end{equation}
Expanding the angular solution in $\eta/\eta_*$ and solving the EOM order-by-order gives,
\begin{equation}\label{eq:bkg_theta_coeff_exp}
    \begin{gathered}
        \bar{\theta}_{\ln}  =\pm \sqrt{\frac{3}{2M(\bar{r}_0) }}\frac{\mpl}{\bar{r}_0 } ; \quad \cQ_{\rm PQ} = \frac{2}{\eta_*} a_{\eq}^2 M(\bar{r}_0) \bar{r}_0^2 \bar{\theta}_{\ln}; \\
        \bar{\theta}_{1} = - \frac{1}{2\eta_*} \bar{\theta}_{\ln}; \quad \bar{\theta}_{2} = \frac{1}{8\eta_*^2} \bar{\theta}_{\ln};\quad \bar{\theta}_{3} = -\frac{1}{24\eta_*^3} \bar{\theta}_{\ln},
    \end{gathered}
\end{equation}
where the initial angular position is arbitrary by shift symmetry, and the sign of $\bar\theta_{\ln}$ specifies the rotation orientation. For the radial coefficients, we similarly get
\begin{equation}\label{eq:bkg_r_coeff_exp}
    \begin{gathered}
         \bar{r}_1 = 0; \quad \bar{r}_2 = 0; \quad 
        \bar{r}_3 = - \left( 9 -   \frac{\bar{r}_0^2\bar{\theta}_{\ln}^2}{2}\frac{\p X}{\p r} \right)^{-1} \frac{2 a_{\eq}^2 }{\eta_* M} \left. \frac{\p U}{\p r} \right|_{\bar{r}_0}  .
    \end{gathered}
\end{equation}

If one further applies the first condition in \eqref{eq:static_r}, $\bar{r}_3$ also vanishes and $\bar{r}$ is static as expected.

\subsection{Tracker Fields}
As a second example of KR transition, we consider a real scalar field $\varphi$ on an exponential potential,
\es{}{
V(\varphi)=V_0 e^{-\lambda \varphi / \mpl}.
}
For models that give this form of a potential, see App.~\ref{sec:exp_pot}.
We consider the initial time point to be in an era where the scalar field dominates the energy density.
Depending on the value of $\lambda$, the scalar field either continues to dominate over any existing radiation component, or reaches a scaling regime where it co-evolves with the radiation component~\cite{Ferreira:1997hj}.
To illustrate this behavior, we momentarily assume that there is no other type of energy density.
Then the homogeneous EOM for $\varphi$,
\es{}{
\ddot{\bvphi} + 3 H\dot{\bvphi} + \p_{\bvphi} V(\bvphi) = 0,
}

admits an exact solution for $\lambda^2<6$,
\es{}{
\bvphi(t) = \frac{\mpl}{\lambda} \ln \left( \frac{V_0 \lambda^4}{2\mpl^4 (6 - \lambda^2)} \right) + \frac{2\mpl}{\lambda} \ln(t \, \mpl).
}
The scale factor and the energy density in the scalar field are then given by,
\es{}{
a(t) \propto t^{2/\lambda^2},~~\rho(\bvphi) = {12\mpl^2 \over \lambda^4 t^2} \propto {1 \over a^{\lambda^2}}.
}
The equation of state can also be computed to be,
\es{}{
w_\varphi = {{1\over 2}\dot{\bvphi}^2 - V(\bvphi) \over {1\over 2}\dot{\bvphi}^2 + V(\bvphi)} = {1\over 3}(\lambda^2-3).
}
For all values of $\lambda$ considered in this work, the early $\varphi$-dominated era has $w_\varphi = \lambda^2/3 - 1 > 1/3$, ranging from $w_\varphi = 1/2$ for $\lambda^2 = 4.5$ to $w_\varphi \approx 0.97$ for our stiffest example, $\lambda^2 = 5.9$.
While pure kination ($w_\varphi = 1$) is reached only as $\lambda \to \sqrt{6}$, with a slight abuse of terminology we still refer to these stiff, $\varphi$-dominated eras as kination.
For later purposes, it is also useful to express this solution in terms of conformal time $\eta$,
\es{Zeroth_analytical1}{a(\eta) = a_0 \eta^{\frac{2}{\lambda^2 - 2}};~~\bvphi(\eta) = \varphi_0 +   \frac{2 \lambda \mpl}{\lambda^2 - 2} \ln (\eta),}
with
\begin{equation*}
\varphi_0 =\frac{\mpl}{\lambda} \ln \left( \frac{a_0^2 (\lambda^2 - 2)^2 V_0}{2 (6 - \lambda^2) \mpl^2} \right) 
\end{equation*}

While this exact solution is valid in the absence of any other energy density, it illustrates several features that remain valid in more general scenarios where either matter and/or radiation might be present.
For example, for $\lambda^2<3$, the scalar field energy density dilutes even slower than matter and therefore it will continue to dominate the energy density of the Universe.
On the other hand, for $\lambda^2>4$, the scalar field energy density dilutes faster than radiation.
Therefore, any existing, but decoupled, radiation energy density will catch up with the scalar field.
Interestingly, in those scenarios, the scalar field does not dilute away, but rather exhibits a scaling behavior~\cite{Ferreira:1997hj, Copeland:1997et}, where it mimics the dilution of the other dominant species.
This can be intuitively understood noting that the energy density in the other species provides a Hubble friction and slows down the field, which also slows the dilution of its energy density. 

\begin{figure}
    \centering
\includegraphics[width=0.8\linewidth]{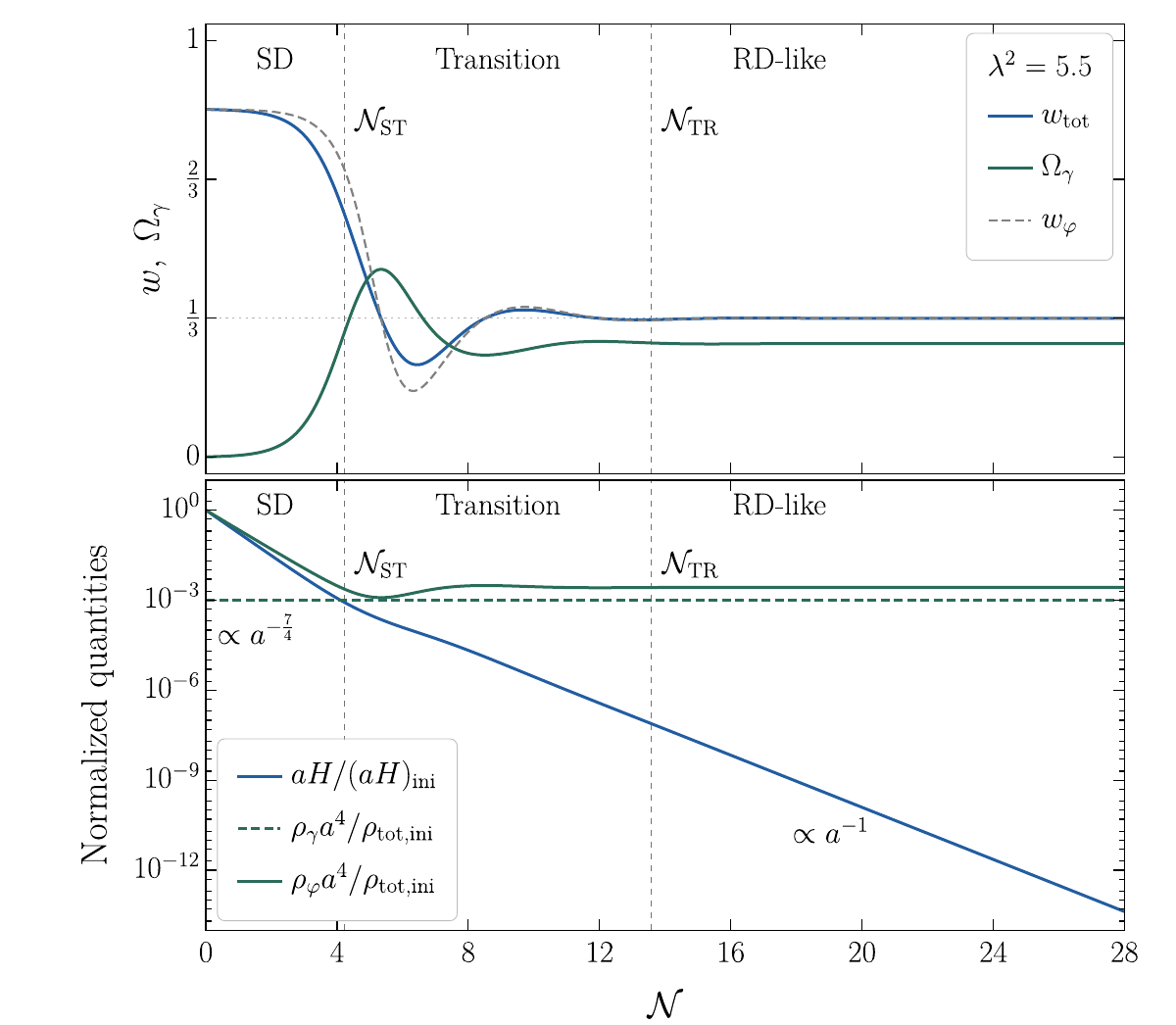}
    \caption{Background evolution of the tracker benchmark $\lambda^2=5.5$ during scalar domination (SD), transition epoch (Transition), and radiation-like epoch (RD-like). The upper panel shows the total and scalar equations of state, $w_{\rm tot}$ and $w_\varphi$, together with the radiation fraction $\Omega_\ra$. The lower panel shows the normalized conformal Hubble scale and rescaled energy densities $\rho_\ra a^4$ and $\rho_\varphi a^4$. The vertical lines mark $\cN_{\rm ST}$, where $w_{\rm tot}$ first reaches the midpoint between its initial value and $1/3$, and $\cN_{\rm TR}$, after which $|w_{\rm tot}-1/3|\leq1/300$, implying RD to a very good approximation. Note, the factor $1/300$ is just one choice; a different choice will lead to a different $\cN_{\rm TR}$, but will not affect the physical GW spectrum. The late regime is RD-like: both components dilute as $a^{-4}$, while the radiation fraction approaches $\Omega_{\ra,\infty}=1-4/\lambda^2 = 3/11$ (derived in~\eqref{eq:rad_fraction_derive}). 
    }
    \label{fig:tracker_bkg}
\end{figure}

To illustrate this, we now introduce a decoupled radiation bath such that homogeneous equations are given by,
\es{}{
	\ddot{\bvphi} + 3 H\dot{\bvphi} + \p_\varphi V(\bvphi) &= 0,\\
\dot{\rho}_{\ra } + 4 H \rho_{\ra} &= 0,\\
\rho_{\ra} + {1 \over 2} \dot{\bvphi}^2 + V(\bvphi)-3 H^2 \mpl^2 &= 0. 
}
We solve these equations numerically and the resulting behavior of the energy densities and equation of state is shown in Figure~\ref{fig:tracker_bkg} for the demonstrative example $\lambda^2= 5.5$.

\begin{figure}
    \centering
\includegraphics[width=0.9\linewidth]{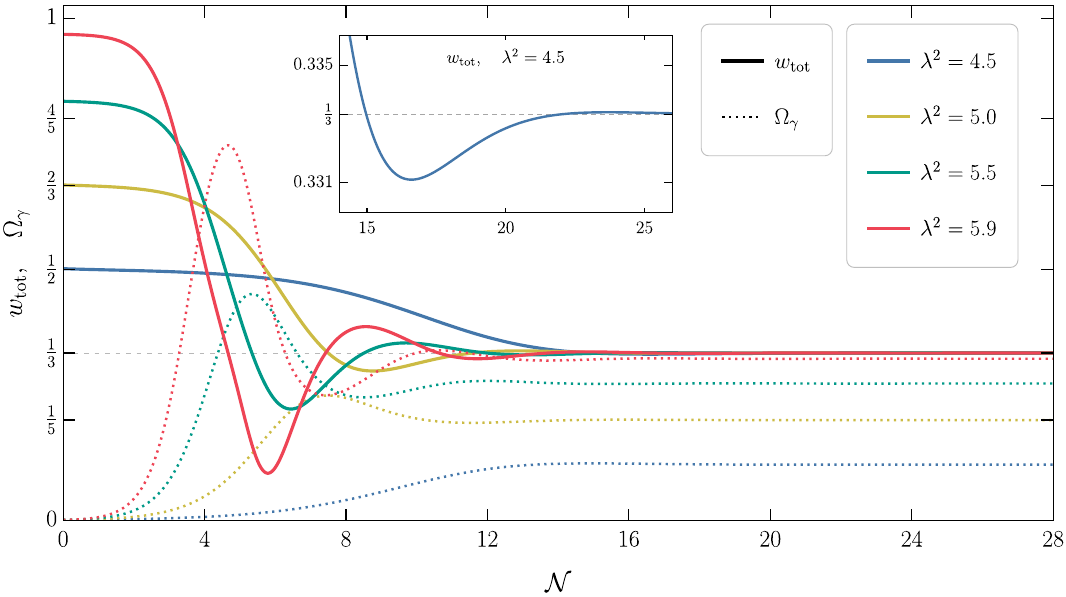}
    \caption{ Dependence of the tracker transition on the exponential potential. Solid curves show $w_{\rm tot}$ and dotted curves show $\Omega_\ra$ for various values of $\lambda^2$, with the common numerical initial conditions used for the benchmark comparison. The early equation of state is $w_{\ini}=\lambda^2/3-1$; the late attractor has $w_{\rm tot}=1/3$ and $\Omega_{\ra,\infty}=1-4/\lambda^2$. The horizontal gray dashed line marks $1/3$. For $\lambda^2>64/15$~\cite{Copeland:1997et}, the EOS $w_{\rm tot}$ exhibits a `bounce' where it becomes smaller than 1/3, before eventually approaching to $1/3$. The inset shows this behavior for $\lambda^2=4.5$. 
    }
    \label{fig:tracker_bg_benchmarks}
\end{figure}

This shows that initially $\rho_{\bvphi}$ indeed dilutes as $1/a^{\lambda^2}$, leading to `scalar domination' (SD).
However, once it becomes comparable to $\rho_\gamma$, it mimics the dilution of the radiation.
Consequently $w$ transitions from $(\lambda^2-3)/3$ to $1/3$.
More examples of this transition are shown in Figure~\ref{fig:tracker_bg_benchmarks} for different values of $\lambda$.
We assume that for successful BBN, the scalar $\varphi$ eventually decays into radiation before BBN.
This decay is not important for the purposes of the present work since the SIGW get generated much before BBN.

\section{Cosmological Perturbations}\label{sec:pert}
In this section, we derive the equations governing the cosmological perturbations.
Throughout we work in the Newtonian gauge,
\es{}{
 \D s^2 = a^2(\eta) \left[
-(1 + 2\Phi^{(1)})\, \D \eta^2
+ (1 - 2\Psi^{(1)})\,\delta_{ij}  \D x^i \D x^j
\right].
}
\subsection{Axion Rotation}
To describe this, we solve for the six first-order perturbations $\Set{\delta^{(1)} r, \delta^{(1)} \theta,\delta_{\ra},v_{\ra}, \Phi^{(1)}, \Psi^{(1)}}$, where $\delta_{\ra}\equiv  \delta \rho_\ra/\bar{\rho}_\ra $ is the normalized density fluctuation.
The variables $v_\ra$ and $v_{\rm ax}$, introduced below, are scalar velocity potentials, defined by the perturbed momentum density $\delta {T}_{i}{}^0=(\bar\rho+\bar p)\p_i v$ for each component. For the axion sector,
\begin{equation}
    v_{\rm ax}=-\frac{M\bar r^\pr\delta r+J\bar\theta^\pr\delta\theta}{M\bar r^{\pr 2}+J\bar\theta^{\pr 2}}.
\end{equation}
On the constant-radius background, this reduces to $v_{\rm ax}=-\delta\theta/\bar\theta^\pr$. Thus $v_{\rm ax}$ characterizes the perturbed fluid motion, whereas $\bar\theta^\pr$ is the homogeneous angular velocity in field space.

Noting that, in general, $v_{\f}$ contains both the perturbation of the radial mode and the angular mode, the projection of perturbation $\delta\sigma= (\delta r, \delta \theta)$ orthogonal to the background field velocity defines an internal entropy variable $v_{\f}^{\perp}$ as 
\begin{equation}\label{eq:def_v_f_perp}
    v_{\f}^\perp\equiv    \left( \bar{r}^{\prime 2} +  \bar{r}^{ 2} \bar{\theta}^{\prime 2}\right)^{-1} \bar{r} \left( \bar{r}^{\prime }  \delta \theta -  \bar{\theta}^{\prime }  \delta r\right).
\end{equation}

A closed system thus requires at least six equations with appropriate boundary conditions. 

The Lagrangian dynamics of the action \eqref{eq:gen_field_action} implies the continuity equation for the scalar field, but not conversely: at first order, conservation constrains only $\bar r^\pr\cE_{\delta r}+\bar r^2\bar\theta^\pr\cE_{\delta\theta}$. For the nontrivial first perturbative order, 
\begin{subequations}\label{eq:cont_eq_f=eom_ord_1}
    \begin{align}
        &\left[0=\delta^{(1)} \nabla_\mu T_{\f}{}_i{}^{\mu}  \right] \iff \left[0= \cE_{\bar{r}}\p_i  (\delta^{(1)} r) + \bar{r}^2  \cE_{\bar{\theta}^\pr} \p_i (\delta^{(1)} \theta) \right];\\
     &\left[0=\delta^{(1)} \nabla_\mu T_{\f}{}_0{}^{\mu}  \right] \iff \left[\begin{aligned}
        0 =& -\bar{r}^\pr \cE_{\delta r} - \bar{r}^2 \bar{\theta}^\pr \cE_{\delta \theta}\\
        &-\cE_{\bar{r}} (\delta^{(1)} r)^\pr - \left[\cE_{\bar{\theta}^\pr} \bar{r}^2 \bar{\theta}^\pr X + \cE_{\bar{r}} \bar r' \p_r\ln M \right]_{\bar{r}} (\delta^{(1)} r)\\
        &- \cE_{\bar{\theta}^\pr} \bar{r}^2 (\delta^{(1)} \theta)^\pr + 2  \left( \bar{r}^\pr \cE_{\bar{r}} + \bar{r}^2 \bar{\theta}^\pr \cE_{\bar{\theta}^\pr} \right) \Phi^{(1)}
    \end{aligned} \right],
    \end{align}
    where the stress tensors are defined as \eqref{eq:stress-tensor_def}.
\end{subequations}

The superscript $(-)^{(1)}$ would be dropped for conciseness from now on. 
The equations for the first-order perturbative field are linearized Euler-Lagrange equations 
\begin{subequations}\label{eq:linearied_EL_eqn}
    \begin{equation}\label{eq:eom_delta_r}
    \begin{aligned}
        0=\cE_{\delta r}=& (\delta r)^{\pr\pr} - \Delta (\delta r)  + \left[ 2 \ch  + \frac{\p_r M }{M} \bar{r}^{\prime }  \right]_{\bar{r} } (\delta r)^\pr - \left[ \frac{2}{\bar{r}} + \frac{\p_r M }{M}  \right]_{\bar{r} } \bar{r }^2 \bar{\theta}^\pr (\delta \theta)^\pr\\
        &+ \left[  \frac{\bar{r}^{\prime 2} -\bar{r}^2 \bar{\theta}^{\prime 2}}{2}  \left( \frac{\p_r^2 M}{M}-\frac{(\p_r M )^2}{ M^2}\right) + a^2 \left( \frac{\p_r^2 U}{M}-\frac{\p_r M \p_r U}{ M^2} \right) \right.\\
        &\hspace{20pt}\left. - \left( \frac{1}{\bar{r}}+ \frac{\p_r M}{ M}\right)\bar{r}\bar{\theta}^{\pr 2}  \right]_{\bar{r} } (\delta r)  + 2a^2 \left.\frac{ \p_r U}{M}\right|_{\bar{r} } \Phi^{} - \bar{r}^{\prime}(\Phi^{\pr} + 3 \Psi^{\pr}) ;
    \end{aligned}
\end{equation}
\begin{equation}\label{eq:eom_delta_theta}
    \begin{aligned}
        0=\cE_{\delta \theta}=&   (\delta \theta)^{\pr\pr} - \Delta (\delta \theta) + \left[ 2 \ch  + \left(\frac{2}{\bar{r}} + \frac{\p_r M}{M}   \right) \bar{r}^{\prime }   \right]_{\bar{r} } (\delta \theta)^\pr - \bar{\theta}^{\prime}(\Phi^{\pr} + 3 \Psi^{\pr})\\
        &+  \bar{r}^{\prime} \bar{\theta}^{\prime} \left[\frac{\p_r^2 M}{M}  - \frac{(\p_r M )^2}{ M^2}  - \frac{2}{\bar{r}^2} \right]_{\bar{r} } (\delta r) + \bar{\theta}^{\prime}  \left[\frac{2}{\bar{r}} +  \frac{\p_r M}{M}    \right]_{\bar{r} } (\delta r)^\pr.
    \end{aligned}
\end{equation}
\end{subequations}
The equations governing the radiation fluid are standard~\cite{Ma:1995ey}, although the Newtonian potentials are determined differently from $\Lambda$CDM,
\begin{subequations}\label{eq:eom_rad_perts}
    \begin{equation}\label{eq:eom_delta_rad}
        0= \cE_{\delta_\ra} =-\delta_\ra^\pr+ \frac{4}{3} k^2 v_\ra + 4 \Psi^{\prime} ;
    \end{equation}
    \begin{equation}\label{eq:eom_v_rad}
        0 = \cE_{v_\ra} =v_{\ra}^\prime   + \frac{1}{4} \delta_{\ra} +  \Phi^{}.
    \end{equation}
\end{subequations}
The perturbative Einstein field equations now produce three component equations. However, due to the constraints imposed by the conservation of the stress-energy tensor (equivalent to the second Bianchi identity), these are redundant. Consequently, any two of the following first three equations are sufficient
\begin{subequations}\label{eq:EFE_pert}
    \begin{equation}\label{eq:EFE_pert_00}
    \begin{aligned}
          6 \ch^2 \Phi^{} + 6 \ch \Psi^{\pr } +2 k^2 \Psi^{}  = - \frac{a^{2}}{\mpl^2}  \left(\bar{\rho}_{\ra} \delta_{\gamma} + \delta \rho_{\f} \bigl(\delta r, \delta \theta, \Phi^{}\bigr) \right);
    \end{aligned}
\end{equation}
\begin{equation}\label{eq:EFE_pert_0i}
    \begin{aligned}
          \ch  \Phi^{} + \Psi^{ \pr }= - \frac{a^{2}}{\mpl^2}  \left(\frac{2}{3} \bar{\rho}_{\ra}  v_{\ra}  +  \cK_{\f} v_{\f} \bigl(\delta r, \delta \theta\bigr)\right);
    \end{aligned}
\end{equation}
\begin{equation}\label{eq:EFE_pert_ij}
    \begin{aligned}
         \Psi^{\pr\pr}  + 2 \ch \Psi^{\pr} + \ch \Phi^{\pr} + \left(2 \ch^\pr + \ch^2 \right) \Phi^{}  =  \frac{a^{2}}{2\mpl^2} \left(\frac{1}{3}\bar{\rho}_{\ra} \delta_{\gamma} + \delta p_{\f} \bigl(\delta r, \delta \theta, \Phi^{}\bigr) \right);
    \end{aligned}
\end{equation}
\begin{equation}\label{eq:EFE_pert_ij_offdiag}
    \begin{aligned}
           \p_i \p^j \left( \Psi^{} - \Phi^{} \right) = \frac{a^{2}}{\mpl^2}  \Sigma^{}{}_{i}{}^j,\quad i \neq j,
    \end{aligned}
\end{equation}
\end{subequations}
where the perturbative state functions of the fluid described by the fields $\Set{\delta \rho_{\f}, v_{\f}, \delta p_{\f} } $ are defined in \eqref{eq:def_f_fluid_states_pert}.
The anisotropic stress $\Sigma^{(1)}$ (defined in~\eqref{eq:stress-tensor_def}) vanishes for this system, leading to $\Psi^{(1)} = \Phi^{(1)}$.

The fluid profile functions are derived from matching a generic fluid stress-energy tensor to the one in field profile, that is, $T_{\mu}{}^{\nu}(\rho_{\f},p_{\f},v_{\f}) = T_{\mu}{}^{\nu} (r,\theta)$. This profile matching remains strictly valid up to at least the first perturbative order, as the EOM's of the fluid state functions are satisfied identically once the underlying field EOM's are applied, for instance 
\begin{equation}
    \left[0=\cE_{\delta p}^{}\right] \iff \left[ 0 = - \cE_{\cJ_{r}}^{} \delta r - \cE_{\cJ_{\theta}}^{} \delta \theta  \right],
\end{equation}
where $\cJ_r $ and $\cJ_\theta$ are current densities defined in \eqref{eq:def_currents} with EOMs in \eqref{eq:eom_currents}. 
We additionally introduce some linear combinations of first-order perturbations that have physical and geometrical meaning. First, we introduce the isocurvature perturbation,
\begin{equation}\label{eq:def_isocur}
    \cS_{\ra,\f}\equiv  3 \ch \left( \frac{\delta \rho_{\ra}}{\bar{\rho}_{\ra}^\pr} - \frac{\delta \rho_{\f}}{\bar{\rho}_{\f}^\pr} \right) = \frac{\delta \rho_{\f}}{2\cK_{\f}} - \frac{3}{4} \delta_{\ra},
\end{equation}
where for the second relation we have used \eqref{eq:rho_ax_prime_kinetic}.
The primordial curvature and isocurvature modes provide the scalar initial conditions whose quadratic products source gravitational waves. 

Second, we introduce the relative velocity $v_{\rel}$, which we define similarly as in~\cite{Kumar:2024hsi},
\begin{equation}\label{eq:def_v_rel}
    v_{\rel} \equiv  v_{\ra} - v_{\f},
\end{equation}
where $v_{\f}$ is the velocity perturbation of the axion field, introduced earlier.

\subsubsection{Initial Condition}
To establish appropriate initial conditions at a small, nonzero initial conformal time $\eta_{\ini}$, one can follow a similar procedure as before and assume the fluctuations admit a Taylor series expansion in $k\eta$, that is,
\begin{equation}
    \begin{gathered}
        Y(k,\eta)= \sum_{i=0}^{\infty}(k\eta)^i Y_i(k)  \in \mathbb{R}[[k\eta]], \qquad 
        \text{for }~ Y \in \Set{\delta r,~ \delta \theta,~ \delta_{\ra},~ v_{\ra}, ~ \Phi^{(1)}},
    \end{gathered}
\end{equation}
where the coefficients $Y_i(k)$ depend on the Fourier wavenumber. 

Substituting these expansions into the first-order system \eqref{eq:linearied_EL_eqn}-\eqref{eq:EFE_pert} and matching order-by-order in $\eta$ provides a linear system for the expansion coefficients. 
Furthermore, once \eqref{eq:static_r} is used, the whole system is significantly simplified at each iteration.
In the absence of anisotropic stress, the linear system of expansion coefficients can be rewritten in the basis of  $\bigl(\Phi^{}_0, (\cS_{\ra,\f})_0, (\cS_{\ra,\f})_1  \bigr) $. The expansion coefficients up to $i=3$ are given in~\eqref{eq:phi_coef_mixed}-\eqref{eq:v_f_perp_exp}.
From now on, we focus on the regular adiabatic growing mode, for which one can set $(\cS_{\ra,\f})_0=(\cS_{\ra,\f})_1=0$, such that isocurvature modes are not excited.

To illustrate the  superhorizon dependence of various variables on $\Phi$, we collect the leading nonzero perturbation terms from the appendix.

For $k\eta\ll1$ and $\eta/\eta_*\ll1$,
\begin{equation}\label{eq:axion_pert_ini}
    \begin{gathered}
        \Phi^{}=\Phi_\ini\left(1-\frac{\eta}{9\eta_*}+\cdots\right),\qquad \Phi^{\pr}=\Phi_\ini\left(-\frac{1}{9\eta_*}+\cdots\right),\\
        \delta\theta=\frac{2}{3}\bar\theta_{\ln}\Phi_\ini\left(1-\frac{2\eta}{3\eta_*}+\cdots\right),\qquad (\delta\theta)^\pr=\bar\theta_{\ln}\Phi_\ini\left(-\frac{4}{9\eta_*}+\cdots\right),\\
        \delta_\ra=-\frac{4}{3}\Phi_\ini\left(1+\frac{\eta}{3\eta_*}+\cdots\right),\qquad v_\ra=-\frac{2}{3}\Phi_\ini\eta\left(1-\frac{\eta}{6\eta_*}+\cdots\right),\\
        \delta r=(\delta r)^\pr=v_\f^\perp=0,
    \end{gathered}
\end{equation}
where $\Phi_\ini \equiv \lim_{\eta\to0}\Phi^{}$. The axion velocity $v_\f=-\delta\theta/\bar\theta^\pr$ agrees with $v_\ra$ through order $\eta^2$, and their first nonzero difference is
\begin{equation}
    v_\rel=v_\ra-v_\f=-\frac{8}{27}\Phi_\ini k^2\eta^3+\cdots.
\end{equation}
For evaluating the GW spectrum,  we use numerical initial data obtained by evaluating the higher-order series in the appendix and their derivatives at $\eta=\eta_\ini$.

\subsection{Tracker Fields}
Following similar steps as before, we now derive the equations for the first-order perturbations for the tracker field scenario in the presence of radiation.
Denoting the fluctuations of the scalar field as $\varphi =\bvphi + \delta\varphi$, these equations are given by
\es{}{
&3\mathcal{H}\,\Phi' + k^2\Phi 
+ 4\pi G a^2 
\left(
\delta_\gamma \bar\rho_\gamma
+ 2V(\bvphi)\Phi
+ 2\bar{\rho}_\gamma \Phi
+ \frac{\partial V}{\partial \varphi} \big|_{\bvphi}\,\delta\varphi
+\frac{\bvphi'\,\delta\varphi'}{a^2}\right)= 0,\\
&\Phi'+{\cal H}\Phi-4\pi G \left(\bvphi'\delta\varphi + {4 a^2\bar{\rho}_{\gamma}\theta_{\gamma} \over 3k^2}\right)=0,\\
&\delta\varphi''+2\mathcal{H}\,\delta\varphi' +k^2\delta\varphi+
a^2\left(2\Phi \frac{\partial V}{\partial \varphi} \big|_{\bvphi}+\delta\varphi\,\frac{\partial^2 V}{\partial \varphi^2} \big|_{\bvphi} \right)
-4\bvphi'\,\Phi' =0,\\
&\delta_{\gamma}' -4\Phi' +{4\over3}\theta_{\gamma} = 0,\\
&\theta_{\gamma}' -k^2 \Phi - {k^2\over 4}\delta_{\gamma} = 0.
}

We have kept only one scalar metric perturbation since the absence of anisotropic stress forces $\Phi=\Psi$, in this set up with a scalar field and tightly-coupled radiation.
It is useful to denote the total density perturbation as,
\es{}{
\delta\rho = \delta_{\gamma} \bar{\rho}_{\gamma} + \left. \frac{\partial V}{\partial \varphi} \right|_{\bvphi} \delta\varphi + \frac{\bvphi' \delta\varphi'}{a^2} - \frac{\bvphi'^2 \Phi}{a^2}.
}
To numerically solve these equations, it is convenient to convert them into a set of first order equations.
Defining $v_{\gamma}=-\theta_{\gamma}/k^2$, and $Q = 4\pi G \left(\bvphi'\delta\varphi - {4 a^2\bar{\rho}_{\gamma} v_{\gamma} / 3}\right)$,

we can rewrite,
\es{}{
\Phi' &= -{\cal H}\Phi + Q,\\
\delta\varphi' &= \chi,\\
\chi' &= -2{\cal H}\chi - k^2 \delta\varphi -a^2(2\Phi\p_\varphi V+\delta\varphi \p^2_\varphi V) + 4 \bvphi'(-{\cal H}\Phi + Q),\\
\delta_{\gamma}' &= 4(-{\cal H}\Phi + Q)+{4 \over 3}k^2 v_{\gamma},\\
v_{\gamma}' &= - \Phi -{1\over 4}\delta_{\gamma}.
}
The above equations also imply, similar to~\eqref{eq:EFE_pert_00},
\es{eq:constraint}{
3\mathcal{H}\Phi' + k^2\Phi + 3\mathcal{H}^2\Phi + 4\pi G a^2 \delta\rho=0 ,\\
\Rightarrow k^2\Phi + 3 {\cal H}Q + {1\over 2 \mpl^2}\left(a^2\delta_{\gamma} \bar{\rho}_{\gamma} + a^2\left. \frac{\partial V}{\partial \varphi} \right|_{\bvphi} \delta\varphi + \bvphi' \delta\varphi' - \bvphi'^2 \Phi\right) = 0,
}
and we use this as a consistency check of the numerical solution.
Note this also determines $\Phi$ algebraically,
\es{}{
\left({\bvphi'^2 \over 2\mpl^2}-k^2\right)\Phi = {1\over 2\mpl^2}\left(a^2\delta_{\gamma} \bar{\rho}_{\gamma} + a^2\p_\varphi V \delta\varphi + \bvphi' \delta\varphi'\right) + 3{\cal H}Q. 
}
\subsubsection{Initial Condition}
We now derive the initial conditions assuming perturbations are adiabatic.
We first write the comoving curvature perturbation ${\cal R}$ in the field and radiation separately.
In Newtonian gauge it is given by,
\es{}{
{\cal R} = \Psi - {\cal H} v,
}
where the scalar velocity potential $v$ is the spatio-temporal component of the energy-momentum tensor $\delta T^0_{\hspace{0.5em}i} = (\bar{\rho} + \bar{p})\p_i v$.
Thus for a scalar field $v = -\delta\varphi/\bvphi'$.
Requiring ${\cal R}_{\varphi} = {\cal R}_{\ra}$  gives $\delta\varphi/\bvphi' =-v_{\gamma}$.

Now, for an adiabatic initial condition, all the perturbation can be described by a single temporal shift $\delta\eta$.
Thus we get (using $\Phi=\Psi$),
\es{}{
\delta\varphi = \bvphi' \delta\eta,~\delta_{\gamma} = -4 {\cal H} \delta\eta,v_{\gamma}=-\delta\eta,~{\cal R} = \Phi+ {\cal H}\delta\eta.
}
To verify the last of these, we recall the general expression~\cite{Malik:2008im}
\es{}{
{\cal R} = \Psi - {{\cal H}({\cal H}\Phi + \Psi') \over {\cal H}'-{\cal H}^2}.
}
Using the background equation,
\es{}{
\mpl^2({\cal H}^2-{\cal H}') = {1\over 2}\bvphi'^2 + {2 \over 3}a^2 \bar{\rho}_{\gamma},
}
and
\es{}{
\Phi' + {\cal H}\Phi = Q = {1 \over 2\mpl^2}(\bvphi'^2 \delta\eta + 4 a^2 \bar{\rho}_{\gamma}\delta\eta/3) = ({\cal H}^2-{\cal H}')\delta\eta,
}
${\cal R}$ indeed reduces to,
\es{}{
{\cal R} = \Phi + {\cal H}\delta\eta.
}
The EOM for $v_{\gamma}$ gives $\delta\eta' = \Phi - {\cal H}\delta\eta$.
This enforces ${\cal R}'=0$.

Now we specialize to the case of scalar field domination at the initial time.
For superhorizon perturbations and (approximately) constant EOS, $\Psi'\approx 0$. Thus
\es{eq:cur_to_phi}{
{\cal R} = {5 + 3 w \over 3(1+w)}\Phi,
}
and $\delta\eta = 2{\cal R}/({\cal H}(5+3w))$.
We can use this to express all the initial condition in terms of ${\cal R}$:
\es{eq:tracker_ini}{
\begin{gathered}
    \delta\varphi = {\bvphi' \over {\cal H}} {2{\cal R} \over 5+3w},\quad 
\delta\varphi'= -(a^2\p_\varphi V+4{\cal H}\bvphi')\delta\eta+\bvphi' {\cal R}, \\
~\delta_{\gamma} = -{8{\cal R} \over (5+3w)}, \quad v_{\gamma} = -{2{\cal R}\over{\cal H}(5+3w)}, \quad \Phi = {3(1+w) {\cal R} \over 5+3w},
\end{gathered}
}
where we have used the EOM for 
\es{}{
{\bvphi}'' + 2 \cH{\bvphi}' + a^2\p_{\bvphi} V(\bvphi) = 0
}

\begin{figure}[htbp]
    \centering
    \includegraphics[width=\linewidth]{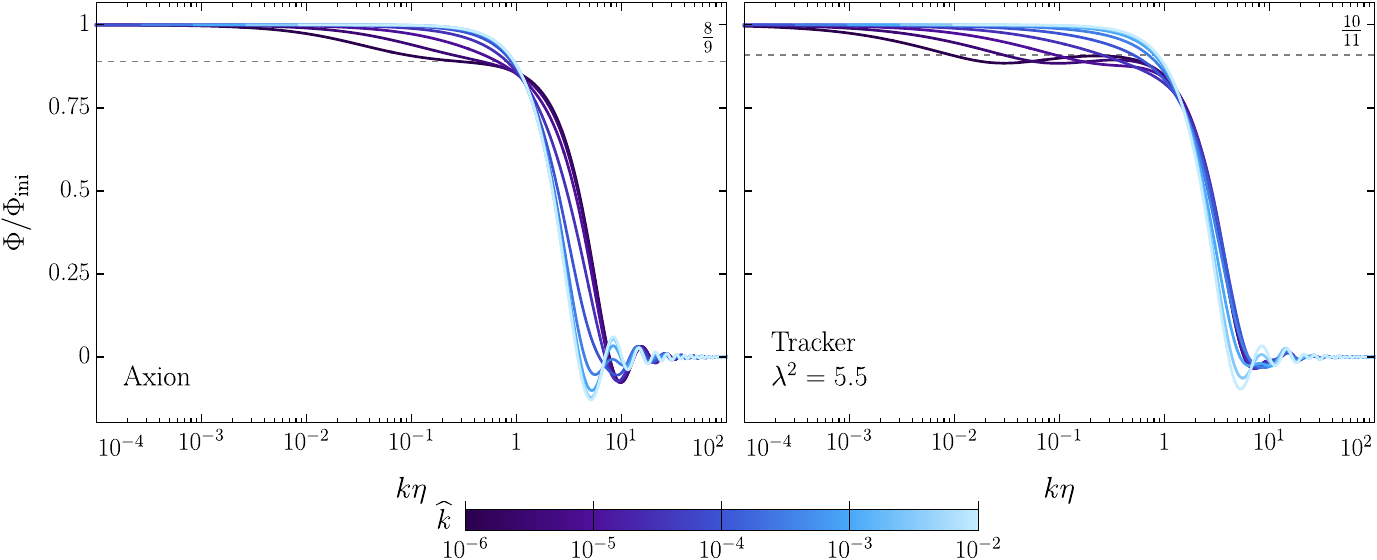}
    \caption{ Evolution of the normalized gravitational potential $\Phi^{}(k,\eta)/\Phi_{\ini}(k)$ for axion rotation (left) and the tracker benchmark $\lambda^2=5.5$ (right), as a function of $x=k\eta$. The curves correspond to several numerical wavenumbers $\widehat k\in [10^{-6},10^{-2}]$, defined in \eqref{eq:num_phy_dictionary}, indicated by the common logarithmic color scale. As expected, for each $k$-mode, the dominant evolution happens after horizon entry, i.e., $k\eta \gtrsim 1$. Smaller (larger) dimensionless wavenumbers correspond to smaller (larger) values of $\widehat{k}$.
}
    \label{fig:phi_axion_tracker}
\end{figure}

Note that this ansatz requires $k\rightarrow 0$ and eq.~\eqref{eq:constraint} is satisfied up to the $k^2\Phi$ term.
Further, for scalar field domination, $w \approx (\lambda^2-3)/3$, while for RD $w \approx 1/3$.
Thus, for a superhorizon mode starting deep in the scalar field domination era and reentering during RD, we expect two plateaus since $\Phi$ transitions from $\lambda^2{\cal R}/(2+\lambda^2)$ to $2{\cal R}/3$ on superhorizon scales.
These two plateaus are shown in Figure~\ref{fig:phi_axion_tracker}, for both axion rotation and tracker scenario, and are present for very small (dimensionless) wavenumbers $\widehat{k}$.
Such modes remain superhorizon throughout the transition.
However, modes with larger $\widehat{k}$ reenter the horizon before the transition and do not exhibit two plateaus.
The above initial condition assumes adiabatic perturbations, and initial conditions for isocurvature perturbation can be derived analogously. 

\section{Gravitational Wave Spectrum}\label{sec:gw}
We compute the scalar-induced gravitational wave spectrum by evolving the background and linear perturbations, solving for the tensor mode kernel given a pair of momenta, and evaluating the remaining convolution by composite Gauss-Legendre quadrature.

\subsection{EOM of Tensor Modes}
The $ij$-component of the second-order Einstein equations determines the tensor perturbation $h_{ij}^{(2)}$, which appears in the spatial metric as 
\begin{equation}
    g_{ij}=a^2\left((1-2\Psi^{(1)}-\Psi^{(2)})\delta_{ij} +\frac12 h_{ij}^{(2)}\right), \qquad
 \partial^i h_{ij}^{(2)}=0,\quad \delta^{ij}h_{ij}^{(2)}=0,
\end{equation}
where vector perturbations and primordial tensors are omitted. 

Using the velocity variables defined in \eqref{eq:def_v_rel} and \eqref{eq:def_v_f_perp}, the terms relevant to the transverse-traceless (TT) projection are 
\begin{equation}\label{eq:2nd_efe_ij_simp}
    \begin{aligned}
         &\frac{1}{4} h_{ij}^{(2){\prime\prime}} +\frac{1}{2} \ch h_{ij}^{(2){\prime}}-\frac{1}{4} \partial_k \partial^k h_{ij}^{(2)} \\
         &= 2\p_i \Phi^{} \p_j \Phi^{}  + \frac{2}{\ch^2 - \ch^\pr} \p_i \left( \ch \Phi^{} + \Phi^{\pr}\right)\p_j \left( \ch \Phi^{} + \Phi^{\pr}\right)\\
         &+ \frac{a^2}{\mpl^2} \frac{\frac{2}{3} \bar{\rho}_\ra }{\frac{2}{3} \bar{\rho}_\ra +\cK_{\f}} 2 \cK_{\f} \p_i v_{\rel} \p_j v_{\rel}  +  \frac{a^2}{\mpl^2} 2 \cK_\f \p_i v_{\f}^\perp \p_j v_{\f}^\perp,\\
         & = 2\p_i \Phi^{} \p_j \Phi^{} + {a^2 \over \mpl^2}\left(2 \cK_{\rm ax} \p_i v_{\rm ax} \p_j v_{\rm ax} + {4\bar{\rho}_\gamma \over 3} \p_i v_\gamma \p_j v_\gamma\right)+  \frac{a^2}{\mpl^2} 2 \cK_\f \p_i v_{\f}^\perp \p_j v_{\f}^\perp,
        \end{aligned}
\end{equation}

Similarly, for the tracker field case we get, 
\begin{equation}\label{eq:2nd_efe_ij_simp_tracker}
\begin{aligned}
&\frac{1}{4}{h}_{ij}^{(2){\prime\prime}}+\frac{1}{2} \mathcal{H} {h}_{ij}^{(2){\prime}}-\frac{1}{4} \partial_k \partial^kh_{ij}^{(2)}= 2 \partial_i \Phi^{}\partial_j \Phi^{} + \frac{a^2}{\mpl^2} \frac{4\bar{\rho}_{\gamma}}{3} \partial_i v_{\gamma} \partial_j v_{\gamma}  + \frac{1}{\mpl^2} \partial_i \delta\varphi\partial_j \delta\varphi.
\end{aligned}
\end{equation}
The various coefficients in the above follow from the background solution.
As a consistency check, we note that~\eqref{eq:2nd_efe_ij_simp} reduces to~\eqref{eq:2nd_efe_ij_simp_tracker} for $v^\perp_{\rm ax}=0$, originating from  $\bar{\theta}'=\delta\theta=0$ for a real scalar field, $v_{\rm ax} \rightarrow - \delta\varphi/\bvphi'$, and $\cK_{\rm ax}\rightarrow \bar{\varphi}'^2/(2a^2)$.

After TT projection and Fourier transformation, 
\begin{equation}
     h_{ij}(\eta,\mathbf x)=\sum_{\lambda=+,\times}\int\frac{\de^3k}{(2\pi)^3} e_{ij}^{\lambda}(\bk)h_{\bk}^{\lambda}(\eta)e^{\iu \bk\cdot\mathbf x}, \qquad h_{\bk}^{\lambda}=e_{ij}^{\lambda}(\bk)h^{ij}(\eta, \bk),
\end{equation}
each tensor polarization obeys, in terms of the variable $x\equiv k\eta$, 
\begin{equation}\label{eq:eom_h_k}
    \p_x^2h_{\bk}+2\frac{\ch}{k}\p_xh_{\bk}+h_{\bk}=\frac{1}{k^2}\cF_{\bk}(x/k),
\end{equation}
where background quantities are evaluated at $\eta=x/k$. 
The source is
\begin{equation}\label{eq:eom_h_k_source}
    \cF_{\bk}(\eta) \equiv  \int_{\mathbb{R}^3} \frac{\de^3 q}{(2\pi)^{3}} e_{ij} (\bk) q_i q_j F(q,p,\eta) \widetilde{\Phi}_{\bq}\widetilde{\Phi}_{\bp},
\end{equation}
where $\bp=\bk-\bq$ with $q\equiv \|\bq\|$, $p\equiv \|\bp\|$, and $\widetilde{\Phi}_{\bk}$ is the superhorizon gravitational potential during scalar field (either axion rotation or tracker) domination.
The polarization tensors (see~\cite{Kumar:2024hsi} for a definition) are normalized by $e_{ij}^{\lambda}e_{ij}^{\lambda'}=\delta_{\lambda\lambda'}$, and we have suppressed the polarization label. 
As an example, taking $\bk$ along the polar axis, the plus polarization gives $e_{ij}(\bk)q_iq_j=q^2\sin^2\theta_q\cos(2\phi_q)/\sqrt{2}$.
The source decomposes as
\begin{equation}\label{eq:source_func_F}
    F(q,p,\eta)\equiv  F_{\Phi}(q,p,\eta) +  F_{v_{\rel}}(q,p,\eta) +  F_{v_{\f}^\perp}(q,p,\eta),~~({\rm axion~rotation})
\end{equation}
where
\begin{subequations}\label{eq:source_components}
    \begin{equation}\label{eq:source_func_F_Phi_Psi}
    \begin{aligned}
        F_{\Phi}(q,p,\eta)& \equiv 4 T_{\Phi_{\bq}} T_{\Phi_{\bp}} + \frac{4(7+3w)}{3(1+w)} T_{\Phi_{\bq}} T_{\Phi_{\bp}} \\
        &+ \frac{16}{3(1+w)} \left( \ch^{-1}  T_{\Phi_{\bq}} T_{\Phi_{\bp}}^\pr +  \ch^{-1}  T_{\Phi_{\bp}} T_{\Phi_{\bq}}^\pr + \ch^{-2} T_{\Phi_{\bq}}^\pr T_{\Phi_{\bp}}^\pr  \right),
    \end{aligned}
\end{equation}
\begin{equation}\label{eq:source_func_F_v_rel}
    F_{v_{\rel}}(q,p,\eta) \equiv  12(1+w) \left(1 - \Omega_{\ra}^H \right) \Omega_{\ra}^H\ch^2  T_{v_{\rel} ,\bq}T_{v_{\rel} ,\bp},
\end{equation}
\begin{equation}\label{eq:source_func_F_v_f_perp}
    F_{v_{\f}^\perp}(q,p,\eta)\equiv 12(1+w) \left(1 - \Omega_{\ra}^H \right) \ch^2  T_{v_{\f}^\perp ,\bq}T_{v_{\f}^\perp ,\bp}.
\end{equation}
\end{subequations}
The radiation enthalpy fraction is
\begin{equation}
    \Omega_{\ra}^H\equiv  \frac{\bar{\rho}_\ra + \bar{p}_\ra}{ \bar{\rho}_\tot + \bar{p}_{\tot}} = \frac{\frac{4}{3} \bar{\rho}_\ra}{\frac{4}{3} \bar{\rho}_\ra + 2 \cK_{\f}} = \frac{4}{3(1+w)} \Omega_{\ra}.
\end{equation}
The relative-velocity source is present when both components carry nonzero enthalpy and their velocity perturbations differ. Its coefficient vanishes when only one component is present.

For the tracker field, the source function is 
\begin{equation}\label{eq:source_func_F_tracker}
    \begin{aligned}
F(q,p,\eta)=&8T_{\Phi_{\bq}}T_{\Phi_{\bp}}+ \frac{16}{3(1+w)} \left(T_{\Phi_{\bq}}+\ch^{-1}T'_{\Phi_{\bq}}\right)\left(T_{\Phi_{\bp}}+\ch^{-1}T'_{\Phi_{\bp}}\right)\\
 &+12(1+w)\Omega_\ra^H(1-\Omega_\ra^H)\ch^2  T_{v_{\rel},\bq}T_{v_{\rel},\bp},~~({\rm tracker~field})
\end{aligned}
\end{equation}
where 
\begin{equation}
    v_{\rel}= v_\ra+\frac{\delta\varphi}{\bvphi'},\qquad \Omega_\ra^H=\frac{\frac{4}{3}\bar\rho_\ra}{\frac{4}{3} \bar\rho_\ra +\bvphi'^2/a^2}.
\end{equation}

The transfer functions in~\eqref{eq:source_components} and~\eqref{eq:source_func_F_tracker} satisfy $(-)_{\bq}\equiv T_{(-)_{\bq}}\widetilde\Phi_{\bq}$, with $T_{\Phi_{\bq}}(\eta_{\ini})=1$ in adiabatic setup. 

\subsection{Convolution Kernel and Power Spectrum}
Defining $v\equiv q/k$ and $u\equiv p/k$, we write the sourced tensor perturbation as

\begin{equation}\label{eq:retarded_h_solution}
     h_{\bk}(x)\equiv \frac1{k^2}\int\frac{\de^3q}{(2\pi)^{3}}~ e_{ij}(\bk)q_iq_j\,I(v,u,k,x) \widetilde\Phi_{\bq}\widetilde\Phi_{\bp},
\end{equation}
which is equivalent to the definition of the convolution kernel conventionally applied in semi-analytical calculations, see, e.g.,~\cite{Domenech:2021ztg}. 
Substituting \eqref{eq:retarded_h_solution} and \eqref{eq:eom_h_k_source} into \eqref{eq:eom_h_k} gives the response equation for each scalar mode pair
\begin{equation}\label{eq:eom_I_numeric}
 \p_x^2I+2\frac{\ch}{k}\p_xI+I=F(vk,uk,x/k), \qquad I(x_{\ini})=\p_xI(x_{\ini})=0.
\end{equation}
This initial value problem defines the retarded response kernel and selects the tensor contribution generated after $\eta_{\ini}$, with vanishing initial tensor perturbation. 
Instead of using the conventional Green function technique, we solve~\eqref{eq:eom_I_numeric} directly, evaluating the scalar modes $kv$ and $ku$ at the same conformal time slice $\eta=x/k$.
The initial time is chosen while both scalar modes are superhorizon and the omitted tensor mode production is negligible. 
The time evolution takes into account the full transition of the background cosmology and accumulates the source coherently before any oscillation average is taken.

We perform a rescaling $ I \mapsto aI $ to eliminate the Hubble term in~\eqref{eq:eom_I_numeric},
\begin{equation}\label{eq:eom_aI}
 \p_x^2(aI)+\left(1-\frac{\p_x^2a}{a}\right)aI=aF.
\end{equation}
The utility of this rewriting is that deep in the subhorizon limit and during RD ($|\p_x^2a/a|\ll1$), when the source $F$ is negligible, the rescaled $I$ is given by $aI\simeq A\sin x+B\cos x$, with constant amplitudes at fixed $(v,u,k)$. 
Furthermore, for a deeply subhorizon mode $\ch/k\ll1$, so that the scale factor varies slowly over an oscillation.
The local oscillation average is 
\begin{equation}\label{eq:I_oscillation_average}
 \overline{I^2}\simeq\frac{A^2+B^2}{2a^2}=\frac{1}{2}\left(I^2+ \frac{1}{a^2}\left(\p_x(aI)\right)^2\right).
\end{equation}
This expression extracts the `oscillation average' without an explicit time average or using a  `quarter-phase delayed amplitude', $\overline{I^2} \approx (I^2(x_{\rm late}) + I^2(x_{\rm late} + \pi/2))/2$, which exchanges the sine and cosine contributions, removing the dependence on the oscillation basis up to corrections from the evolving envelope~\cite{Kumar:2024hsi}.

We can further check its  accuracy by extending the time evolution.
With the conventional definition of power spectrum 
\begin{equation}\label{eq:power_spectrum_def}
 \Braket{(-)_{\bk_1}(-)_{\bk_2}} \equiv  (2\pi)^3\delta^{(3)}(\bk_1+\bk_2)\frac{2\pi^2}{k_1^3}\Delta_{(-)}^2(k_1),
\end{equation}
the disconnected contribution for Gaussian primordial perturbations is
\begin{equation}\label{eq:def_h_spectrum}
 \begin{aligned}
 \Delta_h^2(k,x)=\frac14\int_0^\infty\de v \int_{|1-v|}^{1+v}\de u\,
 & \frac{\operatorname{Proj}(u,v)}{u^2v^2} I(v,u,k,x)^2\Delta_{\widetilde\Phi}^2(kv) \Delta_{\widetilde\Phi}^2(ku),
 \end{aligned}
\end{equation}
where $\Delta_h^2$ is the power per polarization and the projector is defined in \eqref{eq:proj_def}. 

Here, we have assumed that the primordial perturbations are Gaussian.
For a tensor metric perturbation $h_{ij}/2$, the energy fraction summed over both polarizations is
\begin{equation}\label{eq:Omega_GW_definition}
 \Omega_{\mathrm{GW}}(k,x) \equiv \frac{1}{3\mpl^2H^2}\frac{\de\rho_{\mathrm{GW}}}{\de\ln k} =\frac{k^2}{24\ch^2}\overline{\Delta_h^2(k,x)},
\end{equation}
with the denominator containing the total energy density in the background.

For the initially growing adiabatic mode with (an initially) constant  EOS $w_{\ini}$ and vanishing leading anisotropic stress, the superhorizon curvature perturbation has been discussed around \eqref{eq:cur_to_phi}, which gives the conversion factor between the Newtonian potential and curvature perturbation.
This relation is $\Phi = 3 {\cal R}/4$ for axion kination ($w_{\ini}=1$), and  $\Phi = \lambda^2 {\cal R}/(\lambda^2+2) $ for tracker field ($w_{\ini}=(\lambda^2-3)/3$).
This factor is raised to the second power in the power spectrum of $\tilde{\Phi}$, suggested by the definition \eqref{eq:power_spectrum_def}, and to the fourth power in the convolution kernel. 
We also use the variables to perform the $u,v$ integrals
\begin{equation}\label{eq:st_variables}
 u\equiv \frac{1+t+s}{2},\qquad v\equiv \frac{1+t-s}{2},\qquad t\in[0,\infty),\quad  s \in [-1,1].
\end{equation}
The Jacobian $\de u\,\de v=\tfrac{1}{2}\de s\,\de t$ is canceled by the exchange symmetry $u\leftrightarrow v$ when restricting to the half-space $ s \in [0,1]$. 
We also define
\begin{equation}\label{def:int_kernel_cI}
\cI(s,t,k)\equiv \lim_{x\to\mathrm{late}} \frac{k^2}{\ch^2}\overline{I\bigl(v(s,t),u(s,t),k,x\bigr)^2},
\end{equation}
where the product becomes constant once sourcing ends and the background approaches $a\propto\eta$ in a background approaching RD.
In terms of $C_\infty\equiv \lim_{\eta \to \infty}a\ch$, the finite-time estimator is
\begin{equation}\label{eq:cI_endpoint_estimator}
 \widehat{\cI}(s,t,k;x) \equiv \frac{k^2}{2C_\infty^2} \left((aI)^2+\bigl(\p_x(aI)\bigr)^2\right),
\end{equation}
where $C_\infty^2 $ has analytical expression \eqref{eq:anal_C_infty}.
Thus, the final expression is given by,
\es{}{
 \Omega_{\mathrm{GW}}(k,x) &= {1 \over 96}\int_0^\infty\de v \int_{|1-v|}^{1+v}\de u\,
\frac{\operatorname{Proj}(u,v)}{u^2v^2} {\cal I}(s(u,v),t(u,v),k) \Delta_{\widetilde\Phi}^2(kv) \Delta_{\widetilde\Phi}^2(ku),\\
 & \approx {1 \over 96}\int_0^\infty\de v \int_{|1-v|}^{1+v}\de u\, \frac{\operatorname{Proj}(u,v)}{u^2v^2} {\cal \widehat{I}}(s(u,v),t(u,v),k, x) \Delta_{\widetilde\Phi}^2(kv) \Delta_{\widetilde\Phi}^2(ku),
}
where in the second line we use the finite-time estimator instead of doing an oscillation average.

\subsection{Composite Gauss-Legendre Convolution}
The momentum space geometric factor is
\begin{equation}\label{eq:GW_geometry_st}
 \frac{\operatorname{Proj}(u,v)}{u^2v^2} \equiv \left(\frac{4v^2-(1-u^2+v^2)^2}{4uv}\right)^2= \frac{t^2(t+2)^2(1-s^2)^2}{ \left((1+t)^2-s^2 \right)^2 } \equiv  {\cal G}(s,t), 
\end{equation}
The late-time spectrum therefore reads
\begin{equation}\label{eq:Omega_GW_st_integral}
 \begin{aligned}
 \Omega_{\mathrm{GW}}(k)\approx \frac{1}{96} \int_0^\infty\de t\int_0^1\de s~ &{\cal G}(s,t) \cI(s,t,k,x_{\rm end})\Delta_{\widetilde\Phi}^2(kv(s,t))\Delta_{\widetilde\Phi}^2(ku(s,t)).
 \end{aligned}
\end{equation}

To evaluate this, we use the Gauss-Legendre quadrature method.
Accordingly, we truncate the $t$ integral at $t_{\max}$ and partition the $t$ interval into bins $[t_m,t_{m+1}]$. 
We implement Gauss-Legendre quadrature of order $n_s$ for the $s$ interval $[0,1]$ and of order $n_m$ on each $t$-bin, with  nodes and weights
\begin{equation}\label{eq:gauss_nodes_weights}
 \begin{aligned}
 s_i&=\frac{1+\xi_i}{2},& \omega_i^s&=\frac{1}{(1-\xi_i^2)[P_{n_s}'(\xi_i)]^2},\\
 t_{mj}&=\frac{t_m+t_{m+1}}{2} +\frac{t_{m+1}-t_m}{2}\xi_{mj},& \omega_{mj}^t&=\frac{t_{m+1}-t_m}{(1-\xi_{mj}^2)[P_{n_m}'(\xi_{mj})]^2},
 \end{aligned}
\end{equation}
where $\xi_i$ and $\xi_{mj}$ are roots of the corresponding Legendre polynomials.

Writing $u_{imj}\equiv u(s_i,t_{mj})$ and $v_{imj}\equiv v(s_i,t_{mj})$, the convolution becomes

\begin{equation}\label{eq:Gauss_sum}
 \begin{aligned}
 \Omega_{\mathrm{GW}}(k)\simeq \frac{1}{96}\left(\frac{3+3w_{\ini}}{5+3w_{\ini}}\right)^4
\sum_m\sum_{i=1}^{n_s}\sum_{j=1}^{n_m}
 &\omega_i^s\omega_{mj}^t {\cal G}(s_i,t_{mj}) \widehat\cI(s_i,t_{mj},k;x_{\rm end})\\[-2pt]
 &\times\Delta_\cR^2(kv_{imj})\Delta_\cR^2(ku_{imj}).
 \end{aligned}
\end{equation}
For each tensor mode wavenumber $k$ and each quadrature pair $(s_i,t_{mj})$, we solve one copy of the second-order response equation~\eqref{eq:eom_I_numeric}, using two scalar transfer solutions at $ku_{imj}$ and $kv_{imj}$. The final convolution is a weighted sum of these responses. 

\begin{figure}[htbp]
    \centering
    \includegraphics[width=\linewidth]{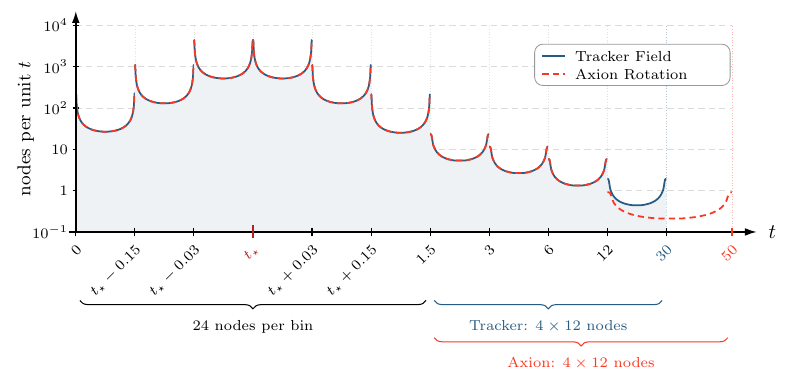}
    \caption{
    Node density of the composite Gauss-Legendre lattice used to evaluate the momentum convolution. We use $n_s=16$, with  $n_m=24$ in each of the six bins below $t=1.5$ and $n_m=12$  in each of the four remaining bins, giving 192 distinct $t$-nodes and 3072 momentum pairs. 
We further illustrate this configuration in Figure~\ref{fig:quadrature_lattice}. We use $t_{\rm max}=50$ for the axion-rotation scenario.} 
    \label{fig:lattice_assignment}
\end{figure}

\begin{figure}[htbp]
    \centering
    \includegraphics[width=\linewidth]{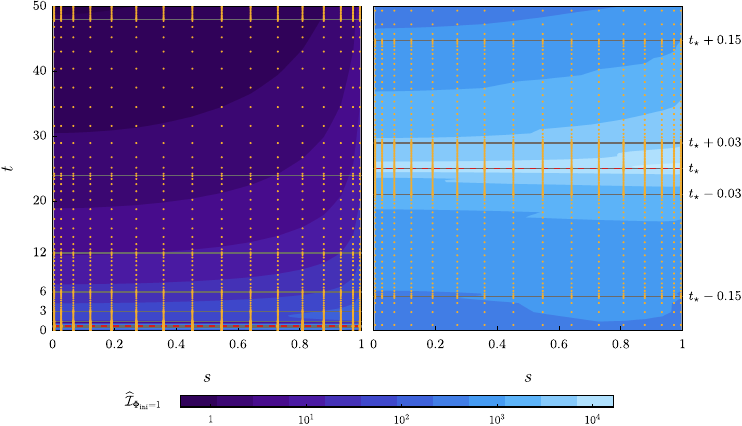}
    \caption{Composite Gauss-Legendre quadrature lattice for the momentum convolution. The left panel shows $s \in [0,1]$ and $t \in [0,50]$; the right panel enlarges the neighborhood of the radiation acoustic resonance $t_\star=\sqrt3-1$ (red dashed line). Yellow points mark the quadrature nodes, with $n_s=16$ and $n_t=192$ nodes, giving 3072 momentum pairs. We use narrow bins around $t_\star$ to resolve the resonance. The colored contours illustrate the momentum dependence of the underlying kernel $ \widehat{\cI}_{\Phi_{\ini}=1}(s,t,k=\cH_{\rm ref};x_{\rm end})$ of axion rotation scenario. 
    Gray solid lines mark the $t$-bin boundaries.}
    \label{fig:quadrature_lattice}
\end{figure}

The kernel can be reused for different input curvature perturbation power spectra $\Delta_\cR^2$ as long as the cosmological history is the same. 
We consider a lattice such that the resonant singularity $t_\star\equiv \sqrt3-1$ is appropriately resolved and use the lattice assignment presented in Figures~\ref{fig:lattice_assignment} and~\ref{fig:quadrature_lattice}.

\subsection{Physical Normalization}\label{sec:physical_norm}
The numerical calculation described above determines the `shape' of the GW spectrum $\Omega_{\rm GW}$.
Its actual frequency dependence and absolute size, after accounting for its redshift to the present epoch, require a physical normalization and a specified thermal history.
This can be done in a standard fashion by applying entropy conservation. 
We review the steps here for completeness (see, e.g.,~\cite{Saikawa:2018rcs}).

Since it is essential to distinguish the dimensionless and physical variables in this section, all the dimensionless variables are labeled by hats. 
With $a_\ini$ denoting the initial scale factor and $\mu$ the numerical inverse time unit, we define
\begin{equation}\label{eq:num_phy_dictionary}
    \begin{gathered}
        \widehat a\equiv \frac{a}{a_\ini},\qquad \widehat t\equiv \mu t,\qquad \widehat\eta\equiv a_\ini\mu\eta,\qquad \cN\equiv \ln\widehat a=\ln\frac{a}{a_\ini},\\
        \widehat H\equiv \frac{H}{\mu},\qquad \widehat{\ch}\equiv \frac{\ch}{a_\ini\mu}=\widehat a\widehat H,\qquad \widehat k\equiv \frac{k}{a_\ini\mu},\\
        \widehat{\bar\rho}_\bullet \equiv \frac{\bar\rho_\bullet }{\mpl^2\mu^2},\qquad \widehat{\bar p}_\bullet \equiv \frac{\bar p_\bullet}{\mpl^2\mu^2},\qquad \widehat U\equiv \frac{U}{\mpl^2\mu^2},\qquad \widehat{\cK}_\bullet \equiv \frac{\cK_\bullet}{\mpl^2\mu^2}.
    \end{gathered}
\end{equation}
We assign a temperature $T_{\rm ref}$ to the radiation bath at a specified epoch $\cN_{\rm ref}=\ln\widehat a_{\rm ref}$. 
During the numerical evolution considered above, with a fixed number of relativistic degrees of freedom, $\bar\rho_\ra\propto a^{-4}$, giving
\begin{equation}\label{eq:ref_radiation_frac}
    \Omega_{\ra,\rm ref}=\frac{\bar\rho_{\ra,\rm ref}}{3\mpl^2H_{\rm ref}^2}=\frac{\widehat{\bar\rho}_{\ra,\ini}e^{-4\cN_{\rm ref}}}{3\widehat H_{\rm ref}^2}.
\end{equation}
Let $D_S$ be a multiplicative factor that captures a potential increase in comoving radiation entropy between $\cN_{\rm ref}$ and the subsequent era, with $D_S=1$ for entropy-conserving evolution. 
Using $\bar\rho_\ra=\pi^2g_{*\rho}T^4/30$ and $s_\ra=2\pi^2g_{*s}T^3/45$, we obtain
\begin{equation}
    a_{\rm ref} = a_0 D_{S}^{-\frac{1}{3}} \left( \frac{g_{* s, 0}}{g_{* s, \rm ref}} \right)^{\frac{1}{3}} \frac{T_{0}}{T_{\rm ref}},\qquad H_{\rm ref} = \left(\frac{\pi^2 g_{* \rho, \rm ref}}{90 \Omega_{\ra, \rm ref}} \right)^{\frac{1}{2}} \frac{T_{\rm ref}^2}{\mpl},
\end{equation}
choosing the present day scale factor $a_{0} = 1$.
These determine both conversion constants,
\begin{equation}
    \mu=\frac{H_{\rm ref}}{\widehat H_{\rm ref}}=\left(\frac{\pi^2g_{*\rho,\rm ref}}{90\Omega_{\ra,\rm ref}}\right)^{\frac{1}{2}}\frac{T_{\rm ref}^2}{\mpl\widehat H_{\rm ref}},\qquad a_\ini=\frac{a_{\rm ref}}{\widehat a_{\rm ref}}.
\end{equation}
Let $k_{\rm ref}= a_{\rm ref} H_{\rm ref} $ be the comoving Hubble wavenumber at the reference time, horizon matching gives ${k}/{k_{\rm ref}}={\widehat k}/{\widehat{\ch}_{\rm ref}}$.
Using the measured value $T_0 = 2.7255 ~\rm K$ for the current CMB temperature \cite{Fixsen_2009}, effective degrees of freedom $g_{*s,0}= 43/11$, and $\mpl = 2.435\times10^{18}~\rm{GeV}$, we finally get
\begin{equation}\label{eq:tracker_horizon_numerical}
    \frac{k_{\rm ref}}{\rm{pc}^{-1}} = 17.14 ~D_{S}^{-\frac{1}{3}} \left(\frac{T_{\rm ref}}{\rm{GeV}}\right)
 \left(\frac{g_{*\rho, \rm ref}}{106.75}\right)^{\frac{1}{2}}
 \left(\frac{g_{*s, \rm ref}}{106.75}\right)^{-\frac{1}{3}}  \Omega_{\ra,\rm ref}^{-\frac{1}{2}},
\end{equation}
where we have normalized to the Standard Model values $ g_{*\rho, \rm ref} = g_{*s, \rm ref} = 106.75$ at high temperatures.
Converting to the present-day frequency leads to,
\begin{equation}
    f_0 \equiv  \frac{k }{2\pi a_0} \implies \frac{f_0 }{\rm Hz} = 1.55 \times 10^{-9} \frac{k}{\rm {pc}^{-1}}.
\end{equation}
To evaluate the present-day GW spectrum, we distinguish the endpoint $\eta_{\rm end}$ of the numerical kernel evolution from the post-thermalization epoch $\eta_{\rm late}$.
That is, we assume the scalar field in the tracker scenario has decayed into the radiation bath by $\eta_{\rm late}$. 
We then assume subsequent free propagation of GW and conservation of the comoving entropy of the thermal bath. The standard redshifting relations then give~\cite{Saikawa:2018rcs}
\begin{equation}\label{eq:Omgea_GW0_def}
    \Omega_{{\rm GW},0}(k)= \Omega_{\ra,0} \frac{g_{*\rho,\rm late}}{g_{*\rho,0}} \left(\frac{g_{*s,0}}{g_{*s,\rm late}}\right)^{\frac{4}{3}} \frac{\Omega_{\rm GW}(k,\eta_{\rm late})}{\Omega_{\ra,\rm late}},
\end{equation}
where $\Omega_{\ra,0}$ refers to the present-day radiation abundance.
With a slight abuse of notation, we use $\Omega_{\ra,0}$ to denote the sum of photon and neutrino energy densities. 
Taking $h^2\Omega_{\ra,0}=4.18\times10^{-5}, ~ g_{*\rho,0}=3.36,~ g_{*\rho,{\rm late}}=g_{*s,{\rm late}}=106.75$, and dropping the $\eta_{\rm late}$ argument
\begin{equation}
     \frac{h^2 \Omega_{{\rm GW},0}(k)}{A_{\cR}^2} \simeq 1.61 \times10^{-5}  \frac{\Omega_{\rm GW}(k)}{A_{\cR}^2 \Omega_{\ra,\rm late}},
\end{equation}
where $h\equiv H_0/\left(100~\mathrm{km\,s^{-1}\,Mpc^{-1}}\right)$ and $A_{\cR} = \Delta_{\cR}^2$ is a constant power spectrum. 
In particular, the standard RD reference value $\Omega_{\rm GW}/A_{\cR}^2\simeq0.82$ becomes $h^2\Omega_{{\rm GW},0}/A_{\cR}^2\simeq1.33\times10^{-5}$ in terms of the present-day abundance.
We now apply these formulae for the two benchmark scenarios of KR transition.

\begin{figure}[htbp]
    \centering
    \includegraphics[width=0.9\linewidth]{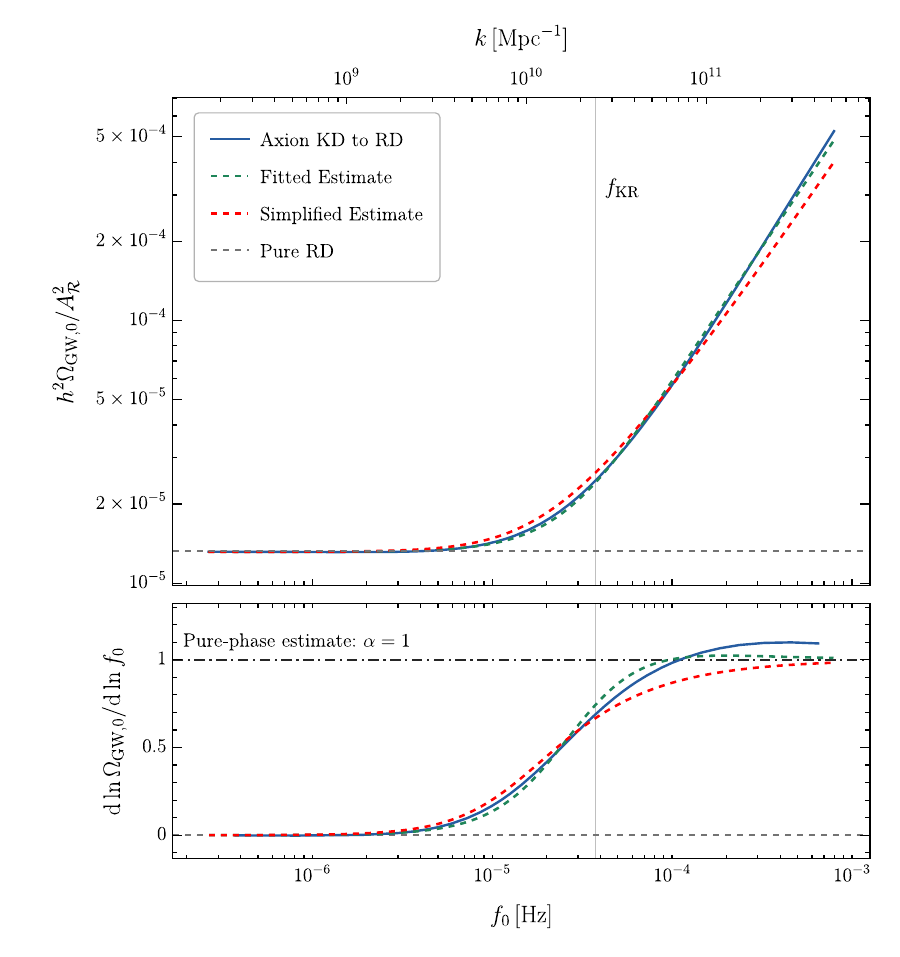}
    \caption{Present-day scalar-induced GW spectrum for the axion KD$\to$RD transition, for a scale-invariant primordial curvature spectrum $\Delta^2_{\cR}=A_{\cR}$. The upper panel shows $h^2\Omega_{\rm GW,0}/A_{\cR}^2$, and the lower one shows the local spectral index $\de \ln\Omega_{\rm GW,0}/\de \ln f_0 $.  The solid blue curve is the numerical result. The green dashed curve is the smooth `fitted' estimate with its effective delay $d \simeq 2.31$ and UV tail fitted to the rising branch by $\cE \simeq 2.86 $ in \eqref{eq:fitted_estimation}; the red dashed curve uses the same IR normalization with both parameters fixed to unity in \eqref{eq:fitted_estimation}. The latter is a simplified estimate since it depends only on the information of the background evolution. 
    The gray dashed line is the pure-RD result, $h^2\Omega_{{\rm GW},0}/A_{\cR}^2\simeq1.328\times10^{-5}$.
    The lower and upper axes show present-day frequency $f_0$ in Hz and comoving wavenumber $k$ in $\mathrm{Mpc}^{-1}$, respectively. The physical scale is fixed by $T_{\rm ref}=10^3\,{\rm GeV}$ at KD-RD equality and the dictionary in \eqref{eq:axion_phys_dictionary}. Note there is a nontrivial enhancement in the UV spectral index comparing to the estimation.  The gray dot-dashed line in the lower panel marks the expected asymptotic KD scaling, $\Omega_{\rm GW,0}\propto f_0$, corresponding to a spectral index of unity. The numerical local index exceeds this value over part of the displayed frequency range.}
    \label{fig:GW_axion_today}
\end{figure}

\paragraph{Axion Rotation.}
We choose $\cN_{\rm ref} $ to be at the axion-radiation equality, $\cN_{\rm KR}$, which is also shown in Figure~\ref{fig:KD_RD_history}.
With the radiation abundance at the start of our numerical solution, $\Omega_{\ra,\ini}=5\times10^{-5}$,
\begin{equation}\label{eq:dict_1_axion}
    \cN_{\rm ref} = \frac{1}{2} \ln \frac{1- \Omega_{\ra,\ini}}{\Omega_{\ra,\ini}} \simeq 4.95, \quad \Omega_{\ra, \rm ref} = \frac{1}{2}, \quad \widehat{\cH}_{\rm ref} \simeq 4.08 \times 10^{-5}.
\end{equation}
Additionally, assigning the radiation bath a reference temperature $T_{\rm ref} = 10^3 ~\rm{GeV}$, at the KR transition, one obtains the dictionary between the numerical and physical variables
\begin{equation} \label{eq:axion_phys_dictionary}
    \begin{gathered}
 k_{\rm ref}\simeq2.42\times10^{10}~{\rm Mpc}^{-1},\qquad
 f_{\rm ref}\simeq3.75\times10^{-5}~\rm{Hz};
 \\
 \frac{k}{{\rm Mpc}^{-1}}\simeq5.94\times10^{14}~ \widehat k,\qquad
\frac{ f_0}{\rm{Hz}}\simeq0.92~ \widehat k;\\
\frac{h^2\Omega_{{\rm GW},0}(k)}{A_{\cR}^2} \simeq  1.61 \times10^{-5}  \frac{\Omega_{\rm GW}(k)}{A_{\cR}^2 },
\end{gathered}
\end{equation}
where $\Omega_{\ra,\rm late} \simeq 1$ and $D_S =1$.
The resulting GW spectrum is shown in Figure~\ref{fig:GW_axion_today}.
\paragraph{Tracker Fields.}
For the tracker background, $w_{\rm tot}$ evolves non-monotonically. 
We choose $\cN_{\rm ref}=\cN_{\rm TR}$, after which $|w_{\rm tot}-1/3|\leq 1/300$. 
For the demonstrative benchmark $\lambda^2=5.5$ shown in Figure~\ref{fig:tracker_bkg}, this gives
\begin{equation}\label{eq:dict_1_tracker}
    \cN_{\rm ref} \simeq 13.6,\quad \Omega_{\ra,\rm ref} \simeq 0.274,\quad \widehat{\cH}_{\rm ref}=4.39\times10^{-8}.
\end{equation}
In this case, the background approaches `radiation-like' expansion while retaining a fractional energy density $4/\lambda^2$ in the scalar field. 
To connect it to standard RD, we assume that the remaining scalar field energy is rapidly transferred to and thermalized with the radiation bath after the scalar field has reached the scaling regime. 
We neglect additional GW production during this conversion.

Denoting the conversion time by $\eta_{\rm cv}$, energy conservation at approximately fixed scale factor gives
\begin{equation}
    \bar\rho_\ra(\eta_{\rm cv}^+)=\bar\rho_\ra(\eta_{\rm cv}^-)+\bar\rho_\varphi(\eta_{\rm cv}^-)\simeq\frac{\bar\rho_\ra(\eta_{\rm cv}^-)}{\Omega_{\ra,\infty}},
\end{equation}
where $\Omega_{\ra}(\eta_{\rm cv}^-)\simeq\Omega_{\ra,\infty}=1-4/\lambda^2$. For unchanged relativistic degrees of freedom, the dilution factor defined as the increase in comoving radiation entropy~\cite{Nakayama:2008wy} is
\begin{equation}\label{eq:tracker_entropy_dilution_factor}
    \frac{T(\eta_{\rm cv}^+)}{T(\eta_{\rm cv}^-)}\simeq\Omega_{\ra,\infty}^{-1/4},\qquad D_S\equiv\frac{(s_\ra a^3)\big|_{\eta_{\rm cv}^+}}{(s_\ra a^3)\big|_{\eta_{\rm cv}^-}}\simeq\Omega_{\ra,\infty}^{-3/4}.
\end{equation}
We assign $T_{\rm ref}=10^3~\mathrm{GeV}$ before conversion and assume $g_{*\rho}=g_{*s}=106.75$ from $\cN_{\rm ref}$ through conversion. 
This implies that $\cN_{\rm ST}$ (cf.~Figure~\ref{fig:tracker_bkg}) corresponds to a much higher temperature.
Comoving radiation entropy is conserved before and after this event, so
\begin{equation}\label{eq:tracker_entropy_redshift}
    a_{\rm ref}=D_S^{-\frac{1}{3}}\left(\frac{g_{*s,0}}{g_{*s,\rm ref}}\right)^{\frac{1}{3}}\frac{T_0}{T_{\rm ref}},\qquad D_S^{-1/3}\simeq0.723\quad(\lambda^2=5.5).
\end{equation}
This factor reduces the physical wavenumber and present-day frequency assigned to a fixed numerical mode relative to the entropy-conserving calibration at the same $T_{\rm ref}$.

\begin{figure}[htbp]
    \centering
    \includegraphics[width=0.9\linewidth]{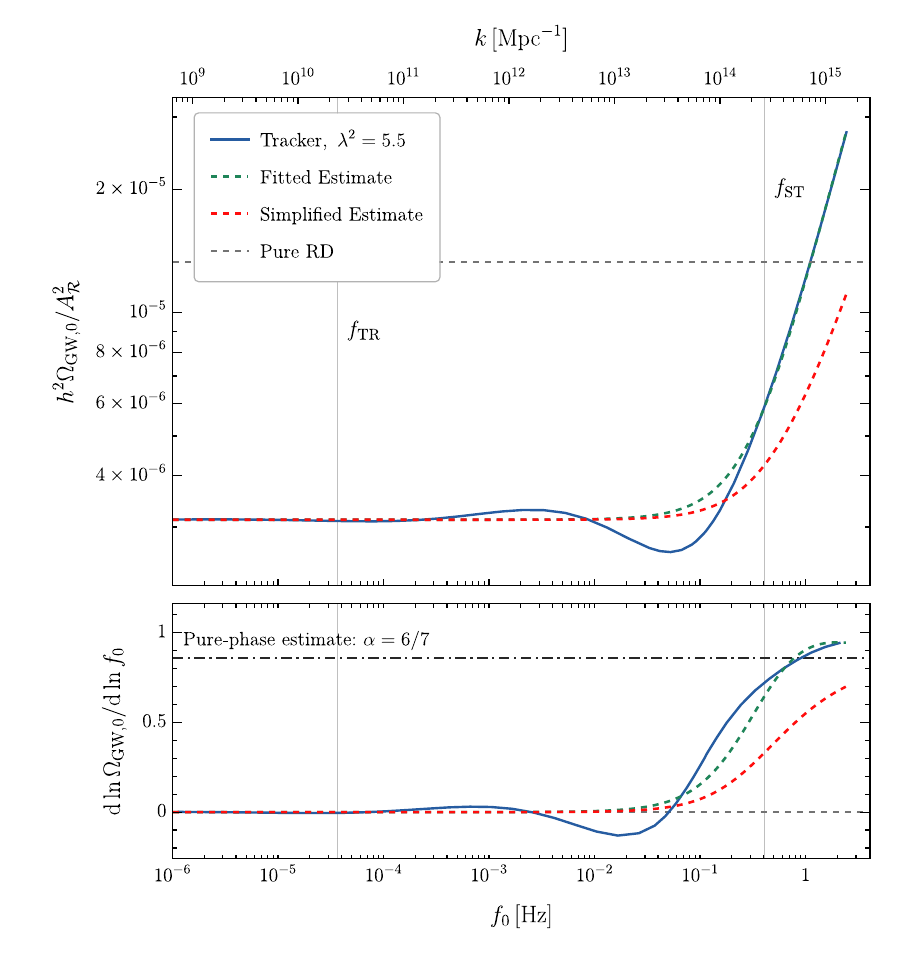}
    \caption{ Present-day scalar-induced GW spectra for the tracker benchmark $\lambda^2=5.5$, assuming a scale-invariant primordial curvature spectrum $\Delta_{\cR}^2=A_{\cR}$. The upper panel shows $h^2\Omega_{\rm GW,0}/A_{\cR}^2$, and the lower one shows the local spectral index $\de \ln\Omega_{\rm GW,0}/\de \ln f_0 $.  The color coding is the same as in Figure~\ref{fig:GW_axion_today}. The fitted estimate has $d \simeq 2.10 $ and $ \cE \simeq 6.54$ in \eqref{eq:fitted_estimation}. We assign $T_{\rm ref}=10^3\,\mathrm{GeV}$ to the radiation bath at $f_{\rm ref}=f_{\rm TR}$. The dictionary is given in \eqref{eq:tracker_phys_dictionary}. 
    The apparent difference in the frequency at which the axion and tracker spectra depart from the pure-RD result partly reflects our choice of reference epoch: $T_{\rm ref}=10^3\,{\rm GeV} $ is assigned at axion-radiation equality for the axion case, but at the end of the extended transition, $\cN_{\rm TR}$ , for the tracker case.
    }
    \label{fig:GW_tracker_today}
\end{figure}

Let $\Omega_{\rm GW}(k)$ denote the settled numerical spectrum normalized to the total energy density just before conversion. 
The conversion preserves the total background energy density and the freely propagating GW density, while increasing the radiation density. Accordingly,
\begin{equation}
    \left.\frac{1}{\bar\rho_\ra}\frac{\mathrm d\rho_{\rm GW}}{\mathrm d\ln k}\right|_{\eta_{\rm cv}^+}\simeq\frac{\Omega_{\rm GW}(k)}{\Omega_{\ra,\infty}}D_S^{-4/3}\simeq\Omega_{\rm GW}(k).
\end{equation}
The post-conversion slice therefore has $\Omega_{\ra,\rm late}\simeq1$ in \eqref{eq:Omgea_GW0_def}. Under these assumptions, the resulting physical dictionary is
\begin{equation}\label{eq:tracker_phys_dictionary}
    \begin{gathered}
        k_{\rm ref}\simeq2.36\times10^{10}~\mathrm{Mpc}^{-1},\qquad f_{\rm ref}\simeq3.66\times10^{-5}~\mathrm{Hz};\\
        \frac{k}{\mathrm{Mpc}^{-1}}\simeq5.38\times10^{17}~\widehat k,\qquad \frac{f_0}{\mathrm{Hz}}\simeq8.32 \times 10^2~\widehat k;\\
        \frac{h^2\Omega_{{\rm GW},0}(k)}{A_{\cR}^2}\simeq1.61\times10^{-5}\frac{\Omega_{\rm GW}(k)}{A_{\cR}^2}.
    \end{gathered}
\end{equation}
The resulting SIGW spectrum is shown in Figure~\ref{fig:GW_tracker_today}.

The amplitude factor in~\eqref{eq:tracker_phys_dictionary} is the same as in pure RD, so the difference in the low-frequency plateau arises from the GW production kernel. 
At late time the scalar carries a fraction $\Omega_{\varphi,\infty} = 4/\lambda^2$ of the energy ($\simeq 0.73$ for $\lambda^2 = 5.5$), as shown in  eq.~\eqref{eq:rad_fraction_derive}. 
Although its equation of state is $1/3$, its fluctuations, like those of any canonical scalar field, have unit sound speed $c_s=1$~\cite{Domenech:2020kqm, Hu:1998kj}. 
This different propagation speed modifies the evolution of $\Phi$ after horizon entry.
In addition, there is also a relative velocity in the presence of radiation, as shown in~\eqref{eq:source_func_F_tracker}. 
In pure RD more than half of $\Omega_{\rm GW} \simeq 0.82\,A_\mathcal{R}^2$ comes from the resonance region $c_s(u+v)=1$, i.e., $u+v=\sqrt{3}$, where pairs of sound waves keep sourcing tensors well after horizon entry. 
For $c_s = 1$ the resonance occurs at $u+v=1$, where both scalar momenta are collinear with $\mathbf{k}$.
However, for that configuration, the TT projection vanishes.
The non-resonant kinematic configurations contribute and the tracker contribution alone is given by, $\Omega_{\rm GW} \simeq 0.14\,A_\mathcal{R}^2$. 
The radiation component still leads to a resonance, as shown in Fig.~\ref{fig:s=0_kernel},  but that contribution is suppressed by roughly $\Omega_\gamma^2$. 
For $\lambda^2 = 5.5$, combining both these tracker and radiation contributions, we find for modes sourced during the scaling regime $\Omega_{\rm GW} \simeq 0.19\,A_\mathcal{R}^2$, compared with $0.82\,A_\mathcal{R}^2$ in pure RD.

We assume that the scalar thermalizes completely after GW production has ended. The radiation density just after conversion then equals the total density just before it, so the common redshift factor acts directly on the pre-conversion $\Omega_{\rm GW}$. This gives $h^2\Omega_{{\rm GW},0}\simeq3.1\times10^{-6}A_{\cR}^2$ for the tracker and $1.33\times10^{-5}A_{\cR}^2$ for pure RD. 
At sufficiently low frequencies, corresponding to modes that enter well after the scalar has decayed, one would get back the pure RD result and thus the very low-frequency plateau will exhibit a `step' from $h^2\Omega_{{\rm GW},0}\simeq3.1\times10^{-6}A_{\cR}^2$ to $1.33\times10^{-5}A_{\cR}^2$ (up to changes due to $g_{*,\rho}, g_{*,s}$).
If instead the pre-existing radiation bath evolved adiabatically to the present without receiving the scalar energy, the same factor would act on $\rho_{\rm GW}/\rho_\gamma=\Omega_{\rm GW}/(1-4/\lambda^2)\simeq0.71\,A_{\cR}^2$.

\subsection{Algebraic Estimation} 
In this subsection we provide some analytical estimate of the SIGW spectrum in Figures~\ref{fig:GW_axion_today} and~\ref{fig:GW_tracker_today}.
We first provide a qualitative explanation of the UV frequency dependence of the SIGW spectra and then follow it up with a more detailed estimate.
We momentarily assume SIGW due to a $k$-mode is produced instantaneously upon mode re-entry when the scale factor is $a_k$ and then GW energy density dilutes as radiation until $a_{\rm obs}$.
Then $\rho_{\rm GW}(k) \sim \rho_{\rm GW,prod} (a_k/a_{\rm obs})^4$.
This can be rewritten as,
\begin{equation}
    \Omega_{\rm GW}(k,a_{\rm obs}) \simeq \Omega_{\rm GW,prod} \frac{\rho_{\rm tot}(a_k)}{\rho_{\rm tot}(a_{\rm obs})} \left(\frac{a_k}{a_{\rm obs}}\right)^4.
\end{equation}
For modes entering during an early phase with constant equation of state $w_{\ini}$, the total energy density scales as $\rho_{\rm tot}(a_k)\propto a_k^{-3(1+w_{\ini})}$.
The horizon entry condition of a $k$-mode is given by $k=a_kH_k\propto a_k^{-(1+3w_{\ini})/2}$. Therefore,
\begin{equation}
    \Omega_{\rm GW}(k)\propto a_k^{1-3w_{\ini}}\propto k^\alpha,\qquad \alpha=\frac{2(3w_{\ini}-1)}{1+3w_{\ini}}.
\end{equation}
Standard RD has $w_{\ini}=1/3$ and gives a flat spectrum, while axion kination has $w_{\ini}=1$ and gives $\Omega_{\rm GW}\propto k$.
For the early scalar-dominated tracker phase, $w_{\ini}=\lambda^2/3-1$, gives $\alpha={2(\lambda^2-4)}/{(\lambda^2-2)}$. 

\begin{figure}[htbp]
    \centering
    \includegraphics[width=0.9\linewidth]{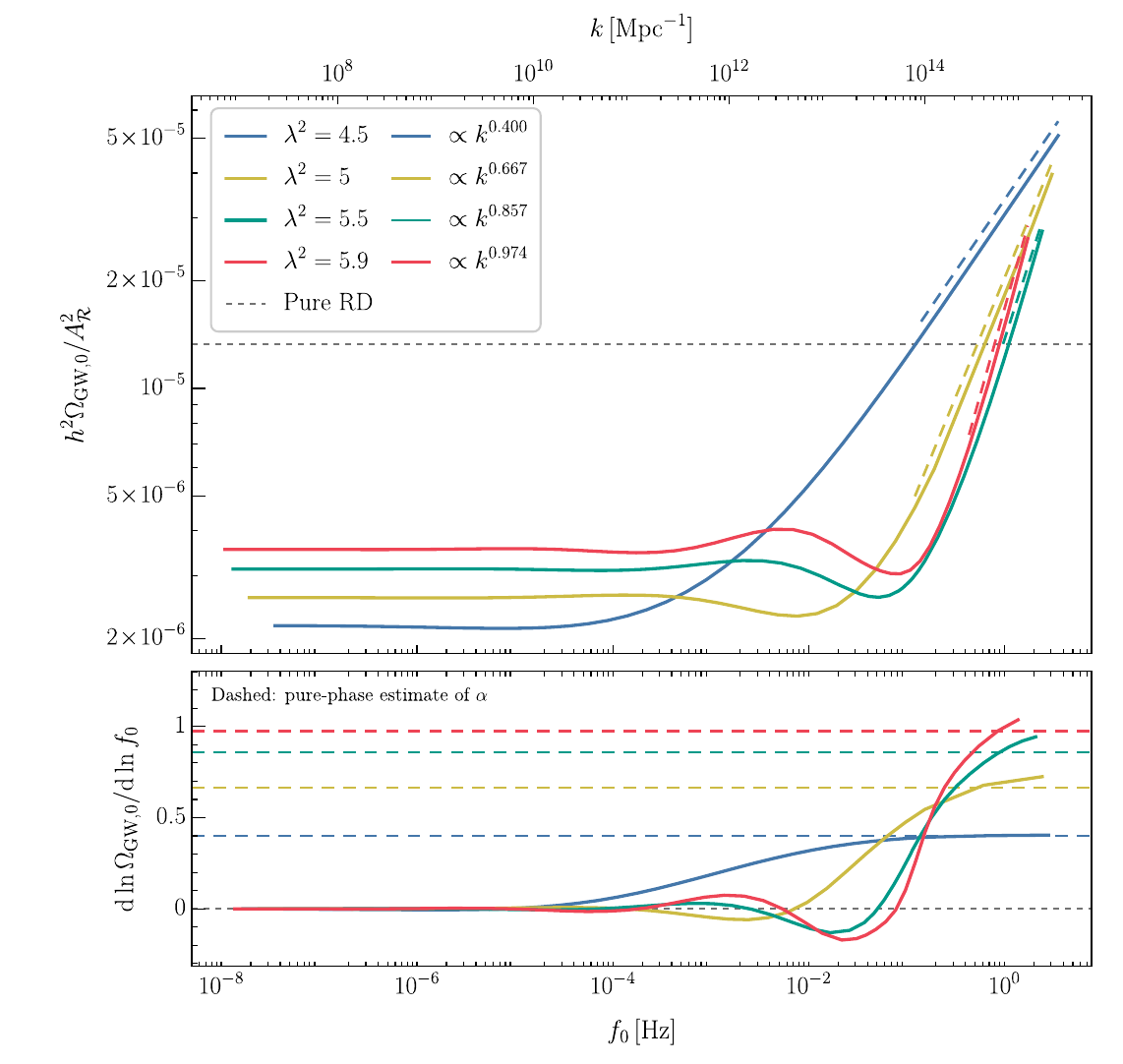}
    \caption{Present-day scalar-induced GW spectra for tracker benchmarks $\lambda^2=4.5$, $5$, $5.5$, and $5.9$, assuming a scale-invariant primordial curvature spectrum $\Delta_{\cR}^2=A_{\cR}$. The upper panel shows $h^2\Omega_{\rm GW,0}/A_{\cR}^2$, and the lower one shows the local spectral index $\de \ln\Omega_{\rm GW,0}/\de \ln f_0 $.  Solid curves show the numerical results. Dashed curves of matching colors indicate the expected UV scaling $\Omega_{\rm GW,0}\propto k^\alpha$ or $f_0^\alpha$, where $\alpha=2(\lambda^2-4)/(\lambda^2-2)$. Note the tracker case also displays a nontrivial enhancement in the UV scale factor comparing to the estimation.  Each benchmark is calibrated by assigning $T_{\rm ref}=10^3\,\mathrm{GeV}$ to the radiation bath at its $\cN_{\rm TR}$.}
    \label{fig:lambda_benchmarks_GW_today}
\end{figure}

This is the dependence we see in Figure~\ref{fig:GW_axion_today} at high frequencies.
Similarly, for the tracker benchmark $\lambda^2=5.5$, leading to $\Omega_{\rm GW}\propto k^{6/7}$.
This is seen in Figures~\ref{fig:GW_tracker_today} and~\ref{fig:lambda_benchmarks_GW_today} at high frequencies.
We now expand upon this discussion and provide fitting formulae.

The late-time normalization in \eqref{eq:cI_endpoint_estimator} has the numerical counterpart 
\begin{equation}
    \widehat C_\infty\equiv \lim_{\widehat\eta\to\infty}\frac{\de\widehat a}{\de\widehat\eta}=\frac{C_\infty}{a_\ini^2\mu},\qquad C_\infty\equiv \lim_{\eta\to\infty}\frac{\de a}{\de\eta}.
\end{equation}
Note for the tracker, these limits refer to the stable continuation of the numerically obtained background cosmology, such that the asymptotic radiation fraction $\Omega_{\ra,\infty}=1-4/\lambda^2$.
In particular, the decay of the tracker field happens afterwards which leads to $\Omega_{\ra,\rm late}\simeq1$. 
Since $\widehat a_\ini=1$, the numerical Friedmann equation gives
\begin{equation}\label{eq:anal_C_infty}
    3\widehat H^2=\frac{\widehat{\bar\rho}_{\ra,\ini}\widehat a^{-4}}{\Omega_\ra} \implies  \left(\frac{\de\widehat a}{\de\widehat\eta}\right)^2=\frac{\widehat{\bar\rho}_{\ra,\ini}}{3\Omega_\ra} \implies \widehat C_\infty^2=\frac{\widehat{\bar\rho}_{\ra,\ini}}{3\Omega_{\ra,\infty}}.
\end{equation}
To interpolate continuously between the early scaling and the late limit, we take
\begin{equation}\label{eq:bkg_superposition}
 \left(\frac{\de\widehat a}{\de\widehat\eta}\right)^2\simeq\widehat C_\infty^2+\widehat C_a\widehat a^{-m},\qquad m=3w_\ini-1>0,
\end{equation}
which is exact for separately conserved kination and radiation fluid, and is an approximation for the tracker scenario. Writing the early-time behavior as $\widehat a\simeq A_{\rm early}\widehat\eta^p$ gives
\begin{equation}\label{eq:khat}
    p=\frac{2}{m+2},\quad \widehat C_a=p^2A_{\rm early}^{m+2},\quad \widehat k=\widehat a_{\rm hc}\widehat H_{\rm hc}, ~\implies~ \widehat k^2=\widehat a_{\rm hc}^{-2}\left(\widehat C_\infty^2+\widehat C_a\widehat a_{\rm hc}^{-m}\right),
\end{equation}
where the subscript $(-)_{\rm hc}$ refers to horizon crossing. 
Approximating production near horizon entry, $\widehat k=\widehat\ch_{\rm hc}$, with scale-independent tensor power, free propagation gives $\overline{\Delta_h^2}/A_\cR^2\propto(\widehat a_{\rm hc}/\widehat a)^2$. Using $\Omega_{\rm GW}\propto(\widehat k/\widehat\ch)^2\overline{\Delta_h^2}$ and the late-time limit $\widehat a\widehat\ch\to\widehat C_\infty$, we obtain
\begin{equation}\label{eq:GW_G_def}
    \frac{\Omega_{\rm GW}}{A_\cR^2}\simeq C_I\frac{\widehat k^2\widehat a_{\rm hc}^2}{\widehat C_\infty^2}\equiv g(\widehat k).
\end{equation}
Here $C_I$ is fixed by the IR plateau, for modes entering during the late radiation-like era satisfy $\widehat k\widehat a_{\rm hc}\simeq\widehat C_\infty$.

Eliminating $\widehat a_{\rm hc}$ using~\eqref{eq:GW_G_def} and the last of~\eqref{eq:khat}, gives the algebraic equation
\begin{equation}\label{eq:alg_eqn_g}
 \left(\frac{g}{C_I}\right)^{\frac{m}{2}} \left(\frac{g}{C_I}-1\right) =\frac{\widehat C_a}{\widehat C_\infty^2}\left(\frac{\widehat k}{\widehat C_\infty}\right)^m \equiv \mathcal B(\widehat k).
\end{equation}
For $m>0$, this equation has a unique physical branch $g\geq C_I$. Its expansions near $\mathcal B=0$ 
\begin{equation}
 \frac{g}{C_I} =1+\mathcal B-\frac{m}{2}\mathcal B^2+O(\mathcal B^3),
\end{equation}
whose leading constant determines the IR plateau. At $\mathcal B\gg1$,
\begin{equation}
 \frac{g}{C_I} =\mathcal B^{2/(m+2)}+\frac{2}{m+2} +O\!\left(\mathcal B^{-2/(m+2)}\right).
\end{equation}
Thus, for the UV limit $\widehat k\gg\widehat C_\infty(\widehat C_\infty^2/\widehat C_a)^{1/m}$
\begin{equation}\label{eq:GW_est_UV}
g(\widehat k)\simeq C_I\left(\frac{\widehat C_a}{\widehat C_\infty^2}\right)^{2/(m+2)}\left(\frac{\widehat k}{\widehat C_\infty}\right)^\alpha,
 \qquad \alpha\equiv \frac{2m}{m+2}.
\end{equation}

The above estimate does not account for the tensor production after the horizon entry. Continued production after horizon entry can be represented phenomenologically by a horizontal shift $d>0$ and an independent amplitude calibration factor $\cE>0$
\begin{equation}\label{eq:fitted_estimation}
 \frac{\Omega_{\rm GW}^{\rm app}}{A_\cR^2} =C_I  +\cE\left(g(\widehat k/d)-C_I \right)  ,
\end{equation}
where the IR plateau is preserved by the additional additive factor. A value $d>1$ shifts the enhancement toward larger wavenumbers, while the UV normalization is multiplied by $\cE d^{-\alpha}$. More explicitly,
\begin{equation}
 \begin{aligned}
\frac{\Omega_{\rm GW}^{\rm app}}{A_\cR^2}=C_I\cE\left(\frac{\widehat C_a}{\widehat C_\infty^2}\right)^{2/(m+2)}\left(\frac{\widehat k}{d\widehat C_\infty}\right)^\alpha+C_I\left(1-\frac{m\cE}{m+2}\right)+O\!\left(\left(\frac{\widehat k}{d\widehat C_\infty}\right)^{-\alpha}\right).
 \end{aligned}
\end{equation}
This interpolation preserves the pure-fluid asymptotic exponent and allows a fit to the smooth transition and rising branch. However, it cannot describe spectral dips, oscillations, and nontrivial power enhancement.

\paragraph{Axion Rotation.}
For the fixed-radius axion solution, $\Omega_{\ra,\infty}\simeq 1$ and $w_\ini \simeq 1$, giving $m=2$ and $\alpha=1$.
This simplicity permits an analytical solution to the algebraic equation \eqref{eq:alg_eqn_g}, taking the positive solution
\begin{equation}
    g(\widehat k) = \frac{C_I}{2} \left( 1 + \sqrt{1+\frac{4\widehat C_a}{\widehat C_\infty^2}\left(\frac{\widehat k}{\widehat C_\infty}\right)^2} \right),
\end{equation}
with a linear UV tail, $\Omega_{\rm GW}/A_\cR^2\propto\widehat k$. In this exact kination+radiation background, $\widehat C_a=\widehat{\bar\rho}_{{\rm ax},\ini}/3$ and $\widehat C_\infty^2=\widehat{\bar\rho}_{\ra,\ini}/3$.

\paragraph{Tracker Fields.}
To obtain the late radiation density fraction $ \Omega_{\ra,\infty}$ in \eqref{eq:anal_C_infty}, recall that $w_\varphi=1/3$ implies $\bar\rho_\varphi=3\dot{\bar\varphi}^{2}/4$. Since $V\propto\exp(-\lambda\bar\varphi/\mpl)$ scales as $a^{-4}$,
\begin{equation}\label{eq:rad_fraction_derive}
    \begin{gathered}
        \lim_{\eta \to \infty}\frac{\de \ln V}{ \de \cN} = - \lim_{\eta \to \infty}\frac{\lambda}{\mpl} \frac{\de \bar\varphi}{\de \cN} = -4 \implies \lim_{\eta \to \infty}\dot {\bar\varphi} \to \frac{4 \mpl H}{\lambda},\\
         \Omega_{\varphi,\infty} =  \lim_{\eta \to \infty}\frac{ \bar \rho_\varphi}{3 \mpl^2 H^2} =  \lim_{\eta \to \infty}\frac{\bar \rho_\varphi}{3 \mpl^2 H^2} = \frac{4}{\lambda^2} \implies  \Omega_{\ra,\infty} = 1-   \frac{4}{\lambda^2} .
    \end{gathered}
\end{equation}
From  \eqref{Zeroth_analytical1}, the early scaling provides
\begin{equation}
    m=\lambda^2-4>0, \qquad  \alpha  =\frac{2(\lambda^2-4)}{\lambda^2-2}.
\end{equation}
For the considering benchmark $\lambda^2=5.5$, the root can be obtained numerically from algebraic equation \eqref{eq:alg_eqn_g}, while \eqref{eq:GW_est_UV} gives the UV asymptote $\Omega_{\rm GW}/A_\cR^2\propto\widehat k^{6/7}$.

The background and UV-scaling constants are collected in Table~\ref{tab:gw_benchmark_constants}.
\begin{table}[htbp]
    \centering
    \setlength{\tabcolsep}{7pt}
    \renewcommand{\arraystretch}{1.25}
    \begin{tabular}{lccccccc}
        \toprule
        Model & $\lambda^2$ & $w_{\ini}$ & $p$ & $m$ & $\alpha$ & $\Omega_{\ra,\infty}$ & $\Phi_{\ini}/\cR$ \\
        \midrule
        Tracker & $4.5$ & $1/2$ & $4/5$ & $1/2$ & $2/5$ & $1/9$ & $9/13$ \\
        Tracker & $5$ & $2/3$ & $2/3$ & $1$ & $2/3$ & $1/5$ & $5/7$ \\
        Tracker & $5.5$ & $5/6$ & $4/7$ & $3/2$ & $6/7$ & $3/11$ & $11/15$ \\
        Tracker & $5.9$ & $29/30$ & $20/39$ & $19/10$ & $38/39$ & $19/59$ & $59/79$ \\
        \midrule
        Axion & NA & $1$ & $1/2$ & $2$& $1$ & $1$ & $3/4$ \\
        \bottomrule
    \end{tabular}
    \caption{ Background and UV-scaling constants for the tracker benchmarks and fixed-radius axion rotation. Here $w_\ini$ is the early scalar-dominated limiting equation of state, $a\propto\eta^p$, and $\bar\rho_\ra/\bar\rho_\varphi\propto a^m$, with the axion density replacing $\bar\rho_\varphi$ in the axion case. The exponent $\alpha=2-2p=2m/(m+2)$ characterizes the UV power-law estimate for the late-time kernel at fixed momentum ratios and its convolution for scale-invariant curvature power. The last two columns give the asymptotic radiation fraction, before tracker field decay, and the growing adiabatic mode's superhorizon ratio $\Phi_\ini/\cR$. Parametric expressions for the tracker scenario are summarized in \eqref{eq:tracker_constants}. }
    \label{tab:gw_benchmark_constants}
\end{table}
For the tracker benchmarks,
\begin{equation}\label{eq:tracker_constants}
    \begin{gathered}
        w_{\ini}=\frac{\lambda^2}{3}-1, \qquad p=\frac{2}{\lambda^2-2}, \qquad m=\lambda^2-4,\\
    \alpha =2-2p=\frac{2m}{m+2},\qquad \Omega_{\ra,\infty}=1-\frac4{\lambda^2}, \qquad \frac{\Phi_{\ini}}{\cR}=\frac{\lambda^2}{\lambda^2+2}.
    \end{gathered}
\end{equation}

\section{Conclusion}\label{sec:conc}
Scalar-induced gravitational waves (SIGW) provide a way to probe the properties of primordial curvature perturbations with comoving wavelengths smaller than a parsec, as well as the equation of state  (EOS) of the universe prior to BBN.
While the SIGW spectrum can be computed analytically for a constant EOS, in general, a numerical approach is necessary.
In this work, we have provided the first full evaluation of the SIGW spectrum during a kination to radiation transition.

We have modeled this transition in two ways.
First, we considered a rotating axion field which leads to an initial epoch of kination which ends via radiation domination.
Second, we considered a kination epoch induced by a scalar field rolling on an exponential potential which eventually tracks the dilution of an existing radiation component.
In this second case, the initial EOS can be anything between $1/3$ and $1$, depending on the scalar potential.
For both these scenarios, we derived the Boltzmann equations for first-order perturbations and solved the system numerically to obtain the SIGW spectrum.

There are several directions for future work.
For both the scenarios, we have only considered the kination to radiation transition.
However, it would be interesting to embed this in a full cosmological evolution where the onset of the kination epoch is described.
In the axion rotation scenario, for example, there could be an initial radiation dominated epoch, which then transitions into an early matter dominated epoch, dominated by the radial mode dynamics.
This can then transition into the kination epoch, dominated by the angular mode.
In this scenario, it would also be important to take into account potential topological defect formation as well as interactions of the field with a thermal bath~\cite{Co:2020dya, Co:2020jtv, Co:2021lkc, Harigaya:2023mhl,Eroncel:2024rpe, Fedderke:2025sic}.
It has also been pointed out that fluctuations in the axion field dilute slower than the homogeneous component~\cite{Eroncel:2025qlk, Eroncel:2025bcb, Bodas:2025eca}.
It would be interesting to consider these effects and study their impacts on SIGW.
We leave these directions for future work.

\section*{Acknowledgment}
We thank Arushi Bodas, Raymond Co, Keisuke Harigaya, and Keisuke Inomata for useful discussions and feedback on the manuscript.
SK is supported in part by the National Science Foundation grant PHY-2609927.  
LTW is supported by the Department of Energy grant DE-SC0009924.

\appendix

\section{Origin of Exponential Potentials}\label{sec:exp_pot}
Here we outline a toy model to illustrate how exponential potentials can arise in higher dimensional theories.
Consider a $D$-dimensional theory with pure gravity and a positive higher-dimensional cosmological constant,
\es{}{
S = {M_D^{n+2} \over 2}\int \D^{4} x \D^ny \sqrt{-G}(R_D - 2\Lambda_D),
}
where $M_D$, $R_D$, and $\Lambda_D$, are the higher-dimensional Planck scale, Ricci scalar, and cosmological constant, respectively.
We parametrize the metric as,
\es{}{
\D s^2 = g_{\mu\nu}(x)\D x^\mu \D x^\nu + b(x)^2 \tilde{g}_{ab}(y)\D y^a \D y^b,
}
where $\mu, \nu$ and $a,b$ indices go over the standard 4D and internal space, respectively.
The (dimensionless) radion $b(x)$ governs the overall size of the internal dimensions.
Here, for simplicity, we have assumed that the other moduli has been stabilized.

Performing dimensional reduction to 4D, we get
\es{}{
R_D = R_4 + {\tilde{R} \over b^2} - 2 n {g^{\mu\nu}\nabla_\mu\nabla_\nu b \over b} - n(n-1) {g^{\mu\nu}\nabla_\mu b \nabla_\nu b \over b^2},
}
where $\tilde{R}$ is the constant curvature of the internal space.
In the following, we denote $\square b = g^{\mu\nu}\nabla_\mu\nabla_\nu b$ and $(\partial b)^2 = g^{\mu\nu}\nabla_\mu b \nabla_\nu b$.
Using $\sqrt{-G} = \sqrt{-g}\sqrt{\tilde{g}}b^n$, and denoting the volume of the internal space $V_n = \int \D^n y \sqrt{\tilde{g}}$, we can write the action as,
\es{}{
S &= {M_D^{n+2} \over 2}V_n\int \D^{4} x b^n\sqrt{-g}(R_4 + {\tilde{R} \over b^2} - 2 n {\square b \over b} - n(n-1) {(\partial b)^2 \over b^2} - 2\Lambda_D),\\
&= {M_D^{n+2} \over 2}V_n\int \D^{4} x b^n\sqrt{-g}(R_4 + {\tilde{R} \over b^2} + n(n-1) {(\partial b)^2 \over b^2} - 2\Lambda_D).
} 
We perform a conformal transformation $g_{\mu\nu}\rightarrow g_{\mu\nu}^E = b^n g_{\mu\nu}$ to go to the Einstein frame,
\es{}{
S = {M_D^{n+2} \over 2}V_n\int \D^{4} x \sqrt{-g}\left(R_4 + {\tilde{R} \over b^{n+2}} - {n(n+2)\over 2} {(\partial b)^2 \over b^2} - {2 \Lambda_D\over b^n}\right),
}
where the derivatives are computed with the Einstein frame metric, and we have used the same notation $R_4$ to denote the Einstein frame Ricci scalar.
We define the 4D Planck scale as $\mpl^2 = M_D^{n+2} V_n$ and define the canonically normalized radion field $\phi = \mpl \sqrt{n(n+2)/2}\ln  b$ to arrive at,
\es{}{
S = \int \D^{4} x \sqrt{-g}\left({\mpl^2 \over 2}R_4 - {1\over 2} (\partial \phi)^2 +{\mpl^2 \over 2} {\tilde{R} \over b^{n+2}}  - {\mpl^2 \over 2}{2 \Lambda_D\over b^n}\right).
}
Thus the scalar potential is given by,
\es{}{
V(\phi) = -{\mpl^2 \over 2} \tilde{R} \exp\left(-\sqrt{{2(n+2) \over n}}{\phi \over \mpl}\right) + \mpl^2 \Lambda_D \exp\left(-\sqrt{{2 n \over n+2}}{\phi \over \mpl}\right).
}
Thus, if the curvature in the internal space vanishes $\tilde{R}=0$, the parameter $\lambda=\sqrt{2n/(n+2)}<\sqrt{2}$.
On the other hand, for vanishing $\Lambda_D$, but negative curvature of the internal space $\lambda = \sqrt{2(n+2)/n}$.
For $n\geq 2$, this gives $\lambda \leq 2$.

A scenario with $\lambda>2$ can be obtained in the presence of certain $p$-branes in the higher dimensional theory.
Consider, for example, a $(3+p)$-brane filling 4D and wrapping a $p$-cycle.
In Jordan frame, this contributes to the 4D action as,
\es{}{
S \supset -T_{3+p} V_p \int \D^4 x \sqrt{-g} b^p.
}
Upon conformal transformation and rewriting this in terms of $\phi$, we get a contribution to the potential,
\es{}{
V(\phi)\supset T_{3+p} V_p \exp\left(-{\sqrt{2} (2n-p)\over \sqrt{n(n+2)}}{\phi \over \mpl}\right).
}
Thus, for $\Lambda_D=\tilde{R}=0$, we have $V_0=T_{3+p}V_p$ and $\lambda = \sqrt{2} (2n-p)/ \sqrt{n(n+2)}$.
As an example, $n=4, p=0$ this gives $\lambda\approx 2.3$.
We also note that for consistent cosmology these simple exponential potentials need to be modified such that $\phi$ can be eventually stabilized or decay into the Standard Model particles.

\section{Fluid Variables and Projection Factor}
\begin{figure}[htbp]
    \centering
    \includegraphics[width=0.5\linewidth]{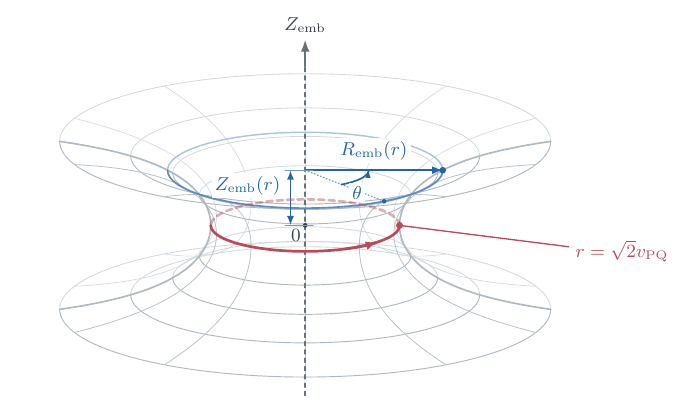}
    \caption{The target space has an hourglass geometry. The fixed-radius solution labeled by the red trajectory is located at the neck of the hourglass. }
    \label{fig:target_space}
\end{figure}

The target-space metric is
\begin{equation}
 G\equiv M(r)\de r^2+J(r)\de\theta^2, \qquad \braket{V,W}_G\equiv G_{AB}V^AW^B, \quad \forall V,W \in T\cM.
\end{equation}
With the isometric embedding coordinates $R_{\rm emb}=\sqrt{J}$ and $\de Z_{\rm emb}=2 \bar r_0^2\de r/\sqrt{r^4+\bar r_0^4}$, where $\bar r_0 = \sqrt{2} v_{\rm PQ}$, the target space is illustrated as Figure~\ref{fig:target_space}. 

Along the background trajectory, with coordinate functions $(\gamma^A)=(\bar r,\bar\theta)$, the coordinate basis is $\{\p_r,\p_\theta\}|_\gamma$. The vectors
\begin{equation}
 \gamma'=\bar r'\p_r+\bar\theta'\p_\theta, \qquad \gamma'_\perp=-\bar r\bar\theta'\p_r +\frac{\bar r'}{\bar r}\p_\theta
\end{equation}
are orthogonal and have equal norm. Unless indicated otherwise, target-space functions below are evaluated on the background $r=\bar r$.

The kinetic densities and currents are
\begin{equation}\label{eq:def_kinetics_field}
 \cK_\f\equiv\frac{\|\gamma'\|_G^2}{2a^2}=\cK_r+\cK_\theta,\qquad
 \cK_r\equiv\frac{M\bar r'^2}{2a^2},\qquad
 \cK_\theta\equiv\frac{J\bar\theta'^2}{2a^2}=\frac{\cQ_{\rm PQ}^2}{2a^6J}.
\end{equation}
\begin{equation}\label{eq:def_currents}
 \cJ_r\equiv\frac{2 \cK_r}{\bar r'} =\frac{M\bar r'}{a^2},\qquad
 \cJ_\theta\equiv\frac{2 \cK_\theta}{\bar \theta'}=\frac{J\bar\theta'}{a^2}=\frac{\cQ_{\rm PQ}}{a^4},\qquad 
 \cQ_{\rm PQ}\equiv a^2J\bar\theta'=\mathrm{const}.
\end{equation}
Their equations of motion read
\begin{subequations}\label{eq:eom_currents}
\begin{align}
 0&=\cE_{\cJ_r} \equiv\cJ_r'+4\ch\cJ_r-\cK_r\frac{\p_rM}{M}-\cK_\theta\p_r\ln J+\p_rU, \label{eq:eom_J_r}\\
 0&=\cE_{\cJ_\theta}\equiv\cJ_\theta'+4\ch\cJ_\theta. \label{eq:eom_J_theta}
\end{align}
\end{subequations}
The background fluid variables are
\begin{subequations}\label{eq:def_f_fluid_states_bkg}
\begin{align}
 \bar\rho_\f&=\cK_\f+U,\label{eq:def_rho_f}\\
 \bar p_\f&=\cK_\f-U.\label{eq:def_p_f}
\end{align}
\end{subequations}
Since the scalar sector is separately conserved, its background energy density satisfies
\begin{equation}\label{eq:rho_ax_prime_kinetic}
    \bar\rho_\f^\pr=-3\ch(\bar\rho_\f+\bar p_\f)=-6\ch\cK_\f,\qquad \cK_\f=-\frac{\bar\rho_\f^\pr}{6\ch},
\end{equation}
which holds for the full radial and angular dynamics and does not require additional conditions.

Let $\delta\gamma=\delta r\,\p_r+\delta\theta\,\p_\theta$ be the linear field perturbation and $\cD_\eta=(\gamma^*\nabla)_{\p_\eta}$ the pullback of the target-space Levi-Civita connection. Using \eqref{eq:eom_J_r}, the linear fluid perturbations are
\begin{subequations}\label{eq:def_f_fluid_states_pert}
\begin{align}
 \delta\rho_\f&=\frac{\Braket{\gamma',\cD_\eta\delta\gamma}_G}{a^2} -2\cK_\f\Phi^{(1)}+\p_rU\,\delta r\notag\\
 &=\cJ_r(\delta r)'+\cJ_\theta(\delta\theta)' +(\cJ_r'+4\ch\cJ_r+2\p_rU)\delta r -2\cK_\f\Phi^{(1)},\label{eq:def_delta_rho_f}\\
 \delta p_\f&=\delta\rho_\f-2\p_rU\,\delta r, \label{eq:def_delta_p_f}\\
 v_\f&\equiv-\frac{\langle\gamma',\delta\gamma\rangle_G}{\|\gamma'\|_G^2}=-\frac{\cJ_r\delta r+\cJ_\theta\delta\theta}{2\cK_\f},\label{eq:def_v_f}
\end{align}
\end{subequations}
The perpendicular projection is
\begin{equation}
 v_\f^\perp\equiv \frac{\Braket{\gamma'_\perp,\delta\gamma}_G}{\|\gamma'\|_G^2} =\frac{\bar r\,\left(\bar r'\delta\theta-\bar\theta'\delta r\right)}{\bar r'^2+\bar r^2\bar\theta'^2}.
\end{equation}
which describes the internal entropy direction.

For each component, the velocity convention is fixed by
\begin{equation}\label{eq:stress-tensor_def}
 \bar T_\mu{}^\nu=
 \begin{bmatrix}-\bar\rho&0\\0&\bar p\,\delta_i{}^j\end{bmatrix},
 \qquad
 \delta^{(1)}T_\mu{}^\nu=
 \begin{bmatrix}
 -\delta\rho&-(\bar\rho+\bar p)\p^jv\\
 (\bar\rho+\bar p)\p_iv&\delta p\,\delta_i{}^j+\Sigma^{(1)}{}_i{}^j
 \end{bmatrix}.
\end{equation}
The total stress tensor is the sum over components. The scalar sector and perfect radiation fluid have $\Sigma^{(1)}{}_i{}^j=0$.

For the disconnected Gaussian contribution, the Wick contractions reduce the TT kinematic factor to
\begin{equation}\label{eq:proj_def}
 \operatorname{Proj}(u,v) \equiv\left(v^2-\frac14(1+v^2-u^2)^2\right)^2,
 \qquad
 {\cal G}(s,t)\equiv\frac{\operatorname{Proj}(u,v)}{u^2v^2},
\end{equation}
where $u=(1+t+s)/2$, $v=(1+t-s)/2$, $t\in[0,\infty)$, and $s \in [-1,1]$.

\section{Analytical Backgrounds and Kernels}
\subsection{Scale Factor and Conformal Hubble Parameter}\label{sec:aH_anal}
For the exact orbit with $\bar{r} = \sqrt{2} v_{\rm PQ}$, the axion and radiation densities scale as $a^{-6}$ and $a^{-4}$, respectively. Define the total density at equality by $\bar\rho_\eq=\bar\rho_\f(a_\eq)+\bar\rho_{\ra}(a_\eq)$, so each component contributes $\rho_\eq/2$. Integrating the spatially flat Friedmann equation with $a(0)=0$ gives
\begin{equation}\label{eq:a_anal_approx}
 \frac{a_{\rm an}^2}{a_\eq^2}=\frac{\eta^2}{\eta_*^2} +\frac{2\eta}{\eta_*},
 \qquad
 \eta_*=\sqrt{\frac{6\mpl^2}{\bar\rho_\eq a_\eq^2}}.
\end{equation}
Consequently,
\begin{equation}\label{eq:conf_H_anal_approx}
 \ch_{\rm an}=\frac{1}{\eta}\frac{1+\eta/\eta_*}{2+\eta/\eta_*},\qquad
 \eta_\eq=(\sqrt2-1)\eta_*,\qquad 
 \ch_\eq=\frac{\sqrt2}{\eta_*}.
\end{equation}
Equivalently, initial densities determine the same solution through
\begin{equation}\label{eq:a_anal_approx_2}
 \frac{a_{\rm an}^2}{a_\ini^2}=\frac{\rho_{\ra,\ini}a_\ini^2}{3\mpl^2}\eta^2+2\sqrt{\frac{\rho_{\f,\ini}a_\ini^2}{3\mpl^2}}\eta.
\end{equation}
The corresponding normalization and equality scale are
\begin{equation}\label{eq:a_ini}
 a_\ini= \frac{\sqrt3\mpl} {\eta_\ini\bigl(\sqrt{\rho_{\f,\ini}+\rho_{\ra,\ini}}+\sqrt{\rho_{\f,\ini}}\bigr)},\qquad
 a_\eq=a_\ini\sqrt{\frac{\rho_{\f,\ini}}{\rho_{\ra,\ini}}},
\end{equation}
\begin{equation}\label{eq:eta_st_explicit}
 \eta_*=\frac{\sqrt3\mpl\sqrt{\rho_{\f,\ini}}}{a_\ini\rho_{\ra,\ini}},\qquad 
 C_\infty \equiv \lim_{\eta\to\infty}a\ch=\frac{a_\eq}{\eta_*}.
\end{equation}
These expressions are exact for separately conserved field and radiation, and they do not describe the full tracker transition.

\subsection{Analytical Kernels for Constant Equation of State Epochs}
\subsubsection{Pure RD}\label{sec:pure_RD_kernel}
For a radiation fluid, the coefficient of the $x^{-2}$ decay is (see eq.~3.25 of~\cite{Domenech:2019quo})
\begin{equation}\label{eq:anal_kernel_RD}
 \begin{aligned}
 \cI^{\rd}(u,v)=&\frac{9(u^2+v^2-3)^2}{32u^6v^6}\Biggl(\left(4uv+(u^2+v^2-3) \ln\left|\frac{3-(u-v)^2}{3-(u+v)^2}\right|\right)^2\\
 &\hspace{30mm}+\pi^2(u^2+v^2-3)^2\Theta(u+v-\sqrt3)\Biggr).
 \end{aligned}
\end{equation}
The GW spectrum
\begin{equation}
 \begin{gathered}
 \Omega_{\rm GW}^{\rd}(k)
 =\frac1{12}\int_0^\infty\de t\int_{-1}^{1}\de s\,
 {\cal G}(s,t)\cI^{\rd}(u,v)
 \Delta_\cR^2(ku)\Delta_\cR^2(kv),
 \end{gathered}
\end{equation}
its value for $\Delta_\cR^2=A_\cR$ is $ {\Omega_{\rm GW}^{\rd}}/{A_\cR^2}\simeq0.82224.$ In our numerical convention,
\begin{equation}\label{eq:comparing_kernel_rd}
 \cI_{\Phi_{\ini}=1}^{\rd} =4^2\left(\frac23\right)^{-4}\cI^{\rd}=81\cI^{\rd}.
\end{equation}
For an adiabatic mode remaining superhorizon through the transition,
\begin{equation}
 \frac{\Phi_{\rd}}{\Phi_{\ini}}=\frac{2/3}{3(1+w_{\ini})/(5+3w_{\ini})}
 =\begin{cases}
 8/9,&\text{initial KD},\\
 2(\lambda^2+2)/(3\lambda^2),&\text{initial SD}.
 \end{cases}
\end{equation}
The rescaled RD references therefore multiply \eqref{eq:comparing_kernel_rd} by $(8/9)^4$ or, for $\lambda^2=5.5$, $(10/11)^4$.
For the tracker, this is a pure-fluid comparison, and the real mixed radiation-scalar, one needs an additional factor $\Omega_{\ra, \infty}$. 

\begin{figure}[htbp]
    \centering
    \includegraphics[width=\linewidth]{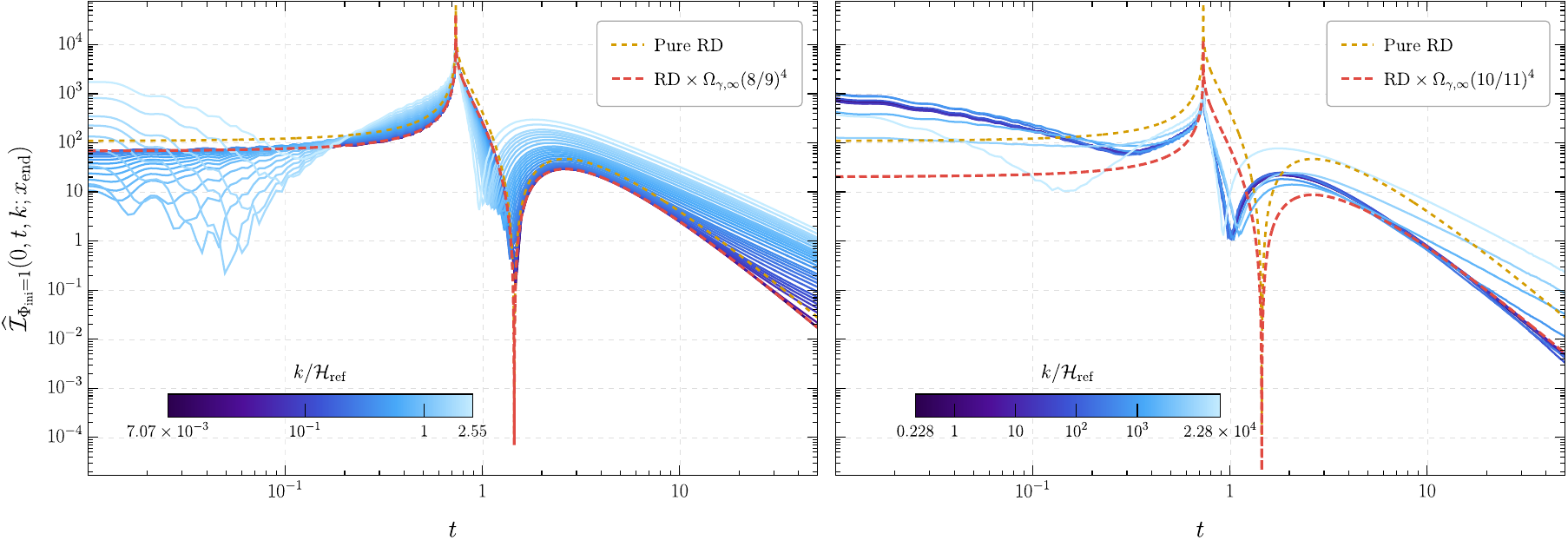}
    \caption{ Equal-momentum slices ($s=0$, hence $u=v=(1+t)/2$) of the finite-time estimator $\widehat{\cI}_{\Phi_{\ini}=1}(0,t,k;x_{\rm end})$ \eqref{eq:cI_endpoint_estimator} for axion rotation (left) and the $\lambda^2=5.5$ tracker (right).  Yellow dashed curves show the pure radiation-fluid reference in the numerical source convention; red dashed curves multiply that reference by $\Omega_{\ra,\infty} (8/9)^4$ and $\Omega_{\ra,\infty}(10/11)^4$, respectively, to account for the superhorizon potential normalization. 
    The analytical radiation kernel is given as \eqref{eq:comparing_kernel_IR_axion} for axion rotation, and \eqref{eq:comparing_kernel_IR_tracker} for the tracker case. For both the panels we see the resonance occurring at $u+v=\sqrt{3}$, which corresponds to $t=\sqrt{3}-1$ here.}
    \label{fig:s=0_kernel}
\end{figure}
We now compare the kernels with the RD scenario.
For the equal-momentum slice $s=0$ in Figure~\ref{fig:s=0_kernel}, the gold dashed ``Pure RD'' curve denotes $81\cI_{\rm RD}^{s=0}(t)$~\eqref{eq:comparing_kernel_rd}. The red dashed comparison curves include the fourth power of the superhorizon potential-transfer ratio and the asymptotic radiation fraction. For the axion rotation case
\begin{equation}\label{eq:comparing_kernel_IR_axion}
    \begin{aligned}
        \cI_{\rm IR}^{s = 0}(t)&= \Omega_{\ra,\infty} \left(\frac89\right)^4 (81\cI_{\rm RD}^{s=0}(t)),
    \end{aligned}
\end{equation}
and for the tracker with $ \lambda^2=5.5$
\begin{equation}\label{eq:comparing_kernel_IR_tracker}
    \begin{aligned}
        \cI_{\rm IR}^{s = 0}(t) &=\Omega_{\ra,\infty} \left(\frac{10}{11}\right)^4 (81\cI_{\rm RD}^{s=0}(t)),
    \end{aligned}
\end{equation}
where $\Omega_{\ra,\infty}=1$ for the axion background, whereas $\Omega_{\ra,\infty}=1-4/\lambda^2=3/11$ for the tracker case. Thus the red curves are respectively $0.62$ and $0.19$ times the gold Pure RD curve.  These reference curves are independent of $k$ and are compared directly with $\widehat{\cI}_{\Phi_\ini=1}(0,t,k;x_{\rm end})$.

\subsubsection{Pure KD}\label{sec:pure_KD_kernel}
Writing $y\equiv(u^2+v^2-1)/(2uv)$, the coefficient of the $x^{-1}$ decay is \cite{Domenech:2019quo}
\begin{equation}\label{eq:anal_kernel_KD}
 \cI^{\kd}(u,v) =\frac{9(1+3y^2)}{4\pi u^2v^2(1-y^2)},\qquad y \in (-1,1).
\end{equation}
At the end of a pure KD phase,
\begin{equation}
 \begin{gathered}
 \Omega_{\rm GW}^{\kd}(k,\eta_{\rm end}) =\frac{k\eta_{\rm end}}{3} \int_0^\infty\de t\int_{-1}^{1}\de s\,{\cal G}(s,t)\cI^{\kd}(u,v) \Delta_\cR^2(ku)\Delta_\cR^2(kv),
 \end{gathered}
\end{equation}
and for $\Delta_\cR^2=A_\cR$, ${\Omega_{\rm GW}^{\kd}}/{A_\cR^2} \simeq2.54648\,k\eta_{\rm end}$. Free propagation of modes sourced well within the initial KD phase gives
\begin{equation}\label{eq:comparing_kernel_kd}
 \frac{\cI_{\rm UV}(u,v,k)}{\widehat k}\simeq\frac{A_{\rm early}^2}{\widehat C_\infty^2}4^2\left(\frac34\right)^{-4}\cI^{\kd}(u,v). 
\end{equation}
For the exact kination plus radiation background in \eqref{eq:a_anal_approx},
\begin{equation}
    \frac{A_{\rm early}^2}{\widehat C_\infty^2}=2\widehat\eta_*,\qquad \frac{\widehat a_\ini^2}{\widehat\eta_\ini\widehat C_\infty^2}=2\widehat\eta_*+\widehat\eta_\ini.
\end{equation}
Thus the finite initial time estimate approaches the exact prefactor when $\widehat\eta_\ini\ll\widehat\eta_*$.

For the equal-momentum slice $s=0$ in Figure~\ref{fig:s=0_kernel_rescaled}, the red dashed ``Pure KD'' curve is the right-hand side of \eqref{eq:comparing_kernel_kd} evaluated on this slice, which simplifies to
\begin{equation}\label{eq:comparing_kernel_kd_explicit}
   \frac{\cI_{\rm UV}^{s=0}(t)}{\widehat k}=\frac{8192\widehat\eta_*}{9\pi}\frac{1+3\big(1-2/(1+t)^2\big)^2}{t(t+2)}.
\end{equation}
It is compared with $\widehat{\cI}_{\Phi_\ini=1}(0,t,k;x_{\rm end})/\widehat k$.

\subsubsection{Pure SD}\label{sec:pure_SD_kernel}
The initial scalar-dominated (SD) tracker phase has $a\propto\eta^p$, $p=2/(\lambda^2-2)$. Setting $\beta=p-1$ in Eq.~(3.19) of \cite{Domenech:2020kqm}, and applying the same normalization and free-propagation conversion gives
\begin{equation}\label{eq:comparing_kernel_scalar}
 \begin{aligned}
\frac{\cI_{\rm UV}(u,v,k)}{\widehat k^{2-2p}}\simeq\frac{A_{\rm early}^2}{\widehat C_\infty^2}\left(\frac{p+1}{2p+1}\right)^{-2}\frac{2^{4p+1}\Gamma(p+\tfrac12)^4}{(uv)^2(1-y^2)^{1-p}}\left(\mathsf P_p(y)^2+\frac4{\pi^2}\mathsf Q_p(y)^2\right),
 \end{aligned}
\end{equation}
where $\mathrm P_\nu^\mu$ and $\mathrm Q_\nu^\mu$ are real Ferrers functions on $ y \in (-1,1)$, and
\begin{equation}
 \begin{aligned}
 \mathsf P_p(y)\equiv\mathrm P_{p-1}^{1-p}(y)  +\frac{p+1}{p}\mathrm P_{p+1}^{1-p}(y),\qquad 
 \mathsf Q_p(y)\equiv\mathrm Q_{p-1}^{1-p}(y) +\frac{p+1}{p}\mathrm Q_{p+1}^{1-p}(y).
 \end{aligned}
\end{equation}
Here $\widehat C_\infty$ refers to the asymptotic radiation-like evolution of the tracker background. The early normalization may be estimated by $A_{\rm early}^2\simeq\widehat\eta_\ini^{-2p}$. The limit $p=1/2$ reproduces \eqref{eq:comparing_kernel_kd}, while $p=4/7$ gives $\cI_{\rm UV}\propto\widehat k^{6/7}$. These UV expressions apply to modes that are already freely propagating well inside the horizon before the initial scaling phase ends.

\begin{figure}[htbp]
    \centering
    \includegraphics[width=\linewidth]{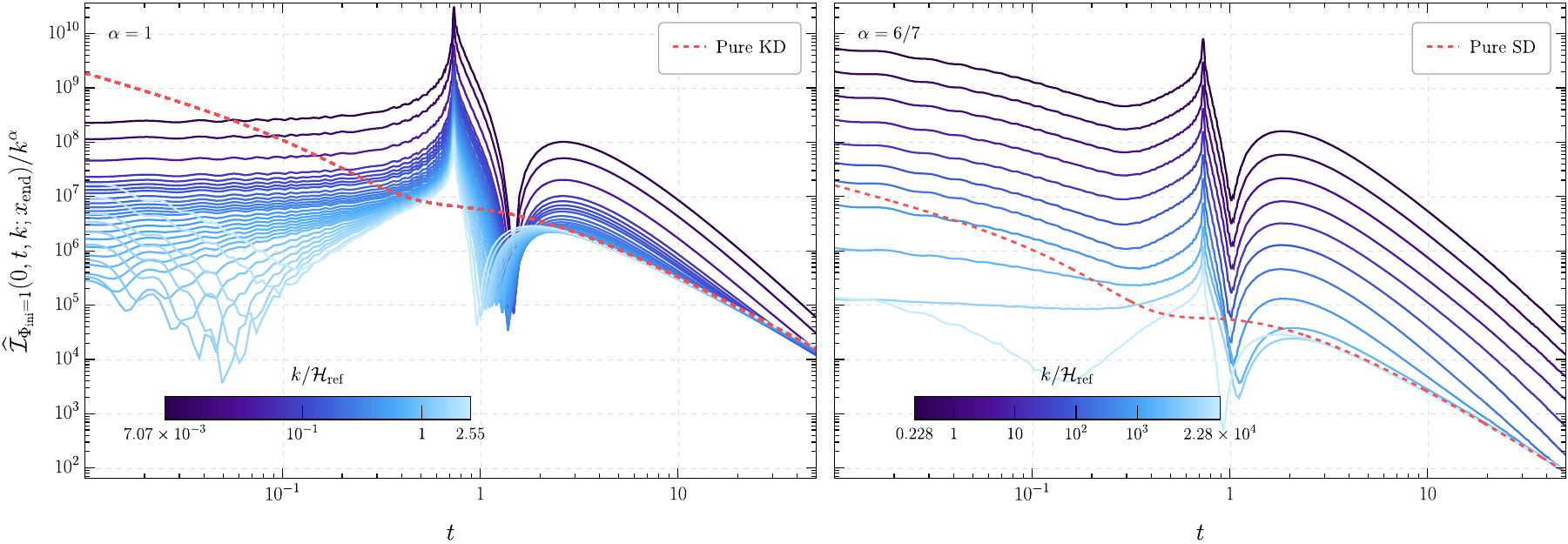}
    \caption{The same $s=0$ kernel slices as in Figure~\ref{fig:s=0_kernel}, divided by $k^\alpha$ to illustrate the UV scaling. The exponents are $\alpha=1$ for axion kination (left) and $\alpha=6/7$ for the $\lambda^2=5.5$ tracker (right). Red dashed curves show the corresponding early-phase analytical kernels propagated with the late-time normalization, i.e.\! the KD reference \eqref{eq:comparing_kernel_kd_explicit} and the scalar-dominated (SD) reference \eqref{eq:comparing_kernel_scalar_explicit}. }
    \label{fig:s=0_kernel_rescaled}
\end{figure}
The red dashed ``Pure SD'' curve in the right panel of Figure~\ref{fig:s=0_kernel_rescaled} is obtained similarly by evaluating the right-hand side of \eqref{eq:comparing_kernel_scalar} at $u=v=(1+t)/2$. For the benchmark $\lambda^2=5.5$,
\begin{equation}\label{eq:comparing_kernel_scalar_explicit}
     \begin{aligned}
        \frac{\cI_{\rm UV}^{s=0}(t)}{\widehat{k}^{6/7}} =&\frac{A_{\rm early}^2}{\widehat C_\infty^2}\left(\frac{15}{11}\right)^2\frac{2^{45/7}\Gamma(15/14)^4}{(1+t)^{16/7}\big(t(t+2)\big)^{3/7}}\left(\mathsf P_{4/7}(y)^2+\frac4{\pi^2}\mathsf Q_{4/7}(y)^2\right)\\
        =&  \frac{1.14348\times10^5}{(1+t)^{16/7}\big(t(t+2)\big)^{3/7}} \left(\mathsf P_{4/7}(y)^2+\frac4{\pi^2}\mathsf Q_{4/7}(y)^2\right),\qquad y=1-\frac{2}{(1+t)^2},
     \end{aligned}
\end{equation}
where $A_{\rm early}^2\simeq\widehat\eta_\ini^{-8/7}$ and $\widehat C_\infty^2=11/9000$ are taken from the same numerical background as the plotted kernels. This curve is compared with $\widehat{\cI}_{\Phi_\ini=1}(0,t,k;x_{\rm end})/\widehat k^{6/7}$. 

\section{Initial Conditions}\label{sec:pert_ini_conditions}
Here, we provide further details regarding the initial conditions for the axion kination scenario.
For the orbit with $\bar r=r_0$ and $\p_rU(r_0)=\p_rJ(r_0)=0$, we select the analytic scalar modes with no independent radial excitation, i.e.,~$\delta r=v_{\f}^{\perp}=0$. With vanishing anisotropic stress, $\Psi^{(1)}=\Phi^{(1)}$.

We define $x=k\eta$, $\kappa=k\eta_*$, and $Q=\sum_{n\in \mathbb{Z}_{+}^0}Q_n x^n$ for $Q\in\{\Phi^{(1)},v_{\ra},\delta_{\ra},\delta\theta\}$. The three independent amplitudes are $\Phi_{\ini} \equiv \lim_{\eta\to0}\Phi^{(1)}$, $\cS_0$, and $\cS_1$, where $\cS_n \equiv (\cS_{\ra,\f})_n$ and $\cS_{\ra,\f}=\delta\rho_{\f}/(2\cK_{\f})-3\delta_{\ra}/4$. With $\Phi^{(1)}_0=\Phi_{\ini}$, the coefficients appearing in the potential are
\begin{subequations}\label{eq:phi_coef_mixed}
 \begin{align}
  \Phi^{(1)}_1&=\frac{-\Phi_{\ini}+2\cS_0}{9\kappa}, \label{eq:phi_coef_mixed_1}\\
  \Phi^{(1)}_2&=\frac{(2-3\kappa^2)\Phi_{\ini}-4\cS_0+2\kappa\cS_1}{24\kappa^2},\label{eq:phi_coef_mixed_2}\\
  \Phi^{(1)}_3&=\frac{(-10+13\kappa^2)\Phi_{\ini}+4(5-\kappa^2)\cS_0-10\kappa\cS_1}{180\kappa^3}.\label{eq:phi_coef_mixed_3}
 \end{align}
\end{subequations}
The coefficients appearing in the radiation velocity are,
\begin{subequations}\label{eq:v_ra_coef_mixed}
 \begin{align}
  kv_{\ra,0}&=-\cS_1,\label{eq:v_ra_coef_mixed_0}\\
  kv_{\ra,1}&=\frac{-2\Phi_{\ini}+\cS_0}{3}, \label{eq:v_ra_coef_mixed_1}\\
  kv_{\ra,2}&=\frac{2\Phi_{\ini}-4\cS_0+3\kappa\cS_1}{18\kappa},\label{eq:v_ra_coef_mixed_2}\\
  kv_{\ra,3}&=\frac{(-6+13\kappa^2)\Phi_{\ini}+2(6-\kappa^2)\cS_0-6\kappa\cS_1}{108\kappa^2}.\label{eq:v_ra_coef_mixed_3}
 \end{align}
\end{subequations}
Radiation continuity and the momentum constraint then determine the remaining coefficients without separate expansions,
\begin{equation}\label{eq:delta_ra_coef_mixed}
 \delta_{\ra,0}=-\frac43(\Phi_{\ini}+\cS_0), \qquad
 \delta_{\ra,n}=4\Phi^{(1)}_n+\frac{4}{3n}kv_{\ra,n-1}, \quad n \in \mathbb{Z}_+,
\end{equation}
\begin{equation}\label{eq:delta_theta_coef_mixed}
 \frac{(\delta\theta)_n}{\bar\theta_{\ln}} =\frac{2(2n+1)}{3}\Phi^{(1)}_n +\frac{2n}{3\kappa}\Phi^{(1)}_{n-1} +\frac{4}{3\kappa}kv_{\ra,n}, \quad n \in \mathbb{Z}_+^0,
\end{equation}
where $\Phi^{(1)}_{-1}\equiv 0$. In particular,
\begin{equation}\label{eq:delta_theta_coef_mixed_0}
 \frac{(\delta\theta)_0}{\bar\theta_{\ln}} =\frac23\Phi_{\ini}-\frac{4}{3\kappa}\cS_1.
\end{equation}
These formulae give initial data up to cubic order, evaluated at $k\eta_{\ini}\ll1$ and $\eta_{\ini}/\eta_*\ll1$, and initial value of the derivatives follow by differentiating the same series.

The entropy and velocity projections follow directly from
\begin{equation}\label{eq:isocurv_coef_mixed}
 \cS_{\ra,\f} =\frac{(\delta\theta)'}{\bar\theta'}-\Phi^{(1)}
  -\frac34\delta_{\ra},\qquad v_{\f}=-\frac{\delta\theta}{\bar\theta'}.
\end{equation}
\begin{equation}\label{eq:v_rel_coef_exp}
 v_{\rel} \equiv v_{\ra}-v_{\f} =v_{\ra}+\frac{\delta\theta}{\bar\theta'}.
\end{equation}
The chosen radial initial data satisfy
\begin{equation}\label{eq:v_f_perp_exp}
 \delta r=(\delta r)'=v_{\f}^{\perp}=0,
\end{equation}
and remain zero under linear evolution. For the regular adiabatic growing mode used in the numerical calculation, $\cS_0=\cS_1=0$ and $\Phi_{\ini}=3\cR/4$. The transfer functions may therefore be initialized with $\Phi_{\ini}=1$. This removes the independent initial entropy amplitudes, although relative entropy and velocity can subsequently develop at finite $k$, as shown in \cite{Kumar:2024hsi}.

\bibliographystyle{utphys}
\bibliography{references}
\end{document}